\documentclass[preprint,3p,times,12pt]{elsarticle}
\biboptions{sort&compress}

\usepackage[utf8]{inputenc}
\usepackage[T1]{fontenc}
\usepackage{textcomp}
\usepackage{amssymb}
\usepackage{amsmath}
\usepackage{booktabs}
\usepackage{graphicx}
\usepackage{subcaption}
\usepackage[version=4]{mhchem}
\usepackage{siunitx}
\usepackage{longtable,tabularx}
\usepackage[dvipsnames]{xcolor}
\usepackage[hyphens]{url}
\usepackage{hyperref}

\newcommand{\We}{\mathrm{We}}
\newcommand{\Rey}{\mathrm{Re}}
\newcommand{\Wel}{\mathrm{We}_l}
\newcommand{\Wesl}{\mathrm{We}_{sl}}
\newcommand{\Wei}{\mathrm{We}_i}
\newcommand{\Wesi}{\mathrm{We}_{si}}
\newcommand{\Weo}{\mathrm{We}_o}
\newcommand{\Weso}{\mathrm{We}_{so}}

\renewcommand{\arraystretch}{1.2}
\journal{International Journal of Multiphase Flow}

\begin{document}

\begin{frontmatter}

\title{Viscous Stability Analysis for Airblast Atomizers at High Weber Numbers}

\author[itp]{Marcos Gómez-Redondo}
%\ead{marcos.gomezr@itpaero.com}
\author[upm]{Daniel Martínez-Ruiz}
%\ead{daniel.mruiz@upm.es}
\author[itp]{Enrique Flores-Montoya}
%\ead{efloresm.ca@gmail.com}

%\fntext[fn1]{Aerodynamics engineer, Aerothermals Department}
%\fntext[fn2]{Associate Professor at ETSIAE-UPM, Fluid Mechanics and Aerospace Propulsion Department}
%\fntext[fn3]{Combustion engineer, Aerothermals Department}

\affiliation[itp]{organization={ITP Aero},
            addressline={Alcobendas, Calle Francisca Delgado 9},
            city={Madrid},
            postcode={28108},
            country={Spain}}
\affiliation[upm]{organization={ETSI Aeronáutica y del Espacio, Universidad Politécnica de Madrid},
            city={Madrid},
            postcode={28040},
            country={Spain}}

\begin{abstract}
In this work, we develop a linear stability analysis for a swirling viscous annular liquid sheet surrounded by two swirling gas streams, a representative configuration of airblast atomizers. The linearized equations are discretized across the three flow regions and the stability analysis is solved numerically as a generalized eigenvalue problem. We focus on high Weber numbers of order $10^{3}$--$10^{4}$, characteristic of the operating domain of airblast atomizers in aeronautical combustion chambers. The viscous analysis is first validated against an inviscid formulation that admits a closed-form expression for the dispersion relation. To evaluate the inviscid dispersion relation at high Weber numbers, we develop a numerical evaluation strategy that combines the exponentially scaled Bessel functions and the Debye uniform asymptotic expansions. The stability of the sheet is then computed for Weber numbers between $10$ and $10^{4}$ and Reynolds numbers between $10^{2}$ and $10^{5}$. Viscosity reduces the maximum growthrate and shifts the most unstable mode toward lower wavenumbers. The impact of viscous effects becomes more pronounced at high Weber numbers, with a reduction of the maximum growthrate of $61\,\%$ at $\We=10^{4}$ and $\Rey=10^{4}$. An energy budget is used to quantify the contribution of the different effects to the growthrate of the two unstable modes over the $(\We,\Rey)$ plane. At low Weber numbers, the forcing on both interfaces contributes to both modes, which correspond to the well-known sinuous and varicose modes. Above $\We\approx50$--$100$, the deformation of the sheet interfaces decouples and each mode is driven by the forcing on a single interface.
\end{abstract}

\begin{keyword}
Airblast atomizer \sep Atomization model \sep Primary breakup \sep Stability analysis \sep Viscous effects \sep Energy budget

\end{keyword}

\end{frontmatter}

\section*{Nomenclature}

{\renewcommand\arraystretch{1.0}
\noindent\begin{longtable*}{@{}l @{\quad=\quad} l@{}}
$A$  & vortex strength, [$m^2/s$]\\
$R$  & interface radius, [$m$] \\
$k$  & axial wavenumber, [$1/m$] \\
$n$  & azimuthal wavenumber, [$-$] \\
$\omega$ & temporal frequency, [$1/s$] \\
$t$      & time, [$s$] \\
$r$      &  radial coordinate, [$m$] \\
$x$      &  axial coordinate, [$m$] \\
$\theta$ &  azimuthal angle, [$rad$] \\
$\rho$   &  fluid density, [$kg/m^3$] \\
$\mu$    &  fluid dynamic viscosity, [$N \ s/m^2$]  \\
$\sigma$   &  surface tension, [$kg/s^2$] \\
$\bar P$  & mean flow pressure, [$N/m^2$] \\
$\bar U$  & mean flow axial velocity component, [$m/s$] \\
$\bar V$  & mean flow radial velocity component, [$m/s$] \\
$\bar W$  & mean flow azimuthal velocity component, [$m/s$] \\
$P'$  & disturbance pressure, [$N/m^2$] \\
$R'$  & disturbance interface displacement, [$m$] \\
$U'$  & disturbance axial velocity component, [$m/s$] \\
$V'$  & disturbance radial velocity component, [$m/s$] \\
$W'$  & disturbance azimuthal velocity component, [$m/s$] \\
$\Omega$  & angular velocity, [$rad/s$]\\
${\rm Re}$ & Reynolds number: $\rho_l U_l R_b/\mu_l$, [$-$]\\
${\rm We}$ & Weber number: $\rho U^2 R_b/\sigma$, [$-$]\\
$h$  & radius ratio: $R_a/R_b$, [$-$]\\
$g$ & gas-to-liquid density ratio, [$-$]\\
$s$ & swirl direction sign: $\pm 1$, [$-$]\\ 
$S$ & swirl-to-axial velocity ratio, [$-$]\\
$\eta$ & dimensionless radial coordinate: $r/R_b$, [$-$]\\
$\kappa$ & dimensionless axial wavenumber: $kR_b$, [$-$]\\
$\varpi$ & dimensionless complex frequency: $\omega R_b/U_l$, [$-$]\\

\multicolumn{2}{@{}l}{Subscripts}\\
$i$ & inner gas\\
$o$ & outer gas\\
$l$	& liquid sheet\\
$a$ & inner interface\\
$b$ & outer interface\\
$si$ & inner gas swirling component\\
$so$ & outer gas swirling component\\
$sl$ & liquid sheet swirling component\\
\multicolumn{2}{@{}l}{Superscripts}\\
$\star$ & dominant mode\\
\multicolumn{2}{@{}l}{Accents}\\
$\textasciicircum $ & denotes amplitude\\

\end{longtable*}}

\section{Introduction}

% Airblast injector technology
Prefilming airblast atomizers are one of the most widely used injection technologies in modern turbofan engines. In these devices, the liquid fuel is injected into the combustion chamber through a thin annular slit. This liquid phase is generally surrounded by two high-velocity swirling jets of air, which deliver the required kinetic energy for disintegration of the fuel sheet~\citep{engelbert1995breakup}. The internal conduits of the liquid injector are designed to also introduce a rotating velocity component on the fuel~\citep{US8096135B2, US6622488B2}. Airblast atomizers produce fine sprays at low fuel-injection pressures, maintain good atomization quality over a wide range of engine loads, and promote a thorough premixing of fuel and air that reduces soot formation, exhaust smoke and flame radiation \citep{Lefebvre1980, LefebvreMcDonell2017, LefebvreBallal2010}. These attributes, together with their compatibility with lean-burn combustor architectures, explain their widespread adoption~\citep{freitag2011study}.

% Motivation for linear stability analysis
Predicting the spray characteristics of the atomizer is crucial for the design of a combustion chamber, as it sets the initial conditions for fuel evaporation, mixing and chemical reaction \citep{both2022evaporation}. In general, it is computationally prohibitive to simultaneously resolve the primary atomization along with the droplet transport, evaporation and combustion~\citep{shinjo2018recent}. This is because primary atomization itself requires multiphase flow simulations which are characterized by sharp interfaces with large fluid-property variations~\citep{ferrando2023modeling, payri2023computational}. Therefore, one typically resorts to Lagrangian combustion simulations where primary atomization is not resolved~\citep{carpio2020hysteresis,both2022evaporation}. In that case, the result of the primary atomization process enters the simulation through prescribed droplet and velocity distributions imposed as a boundary condition. In the absence of reliable experimental data, low-order atomization models are required to initialize these distributions. Furthermore, during the early design stages of the atomizer, low-order models are also very useful, since they allow for extensive parametric studies and can be integrated within optimizers and other design tools. Primary atomization models seek to predict the breakup length, $L_b$ and the initial droplet size, $D_p$. From that information, it is possible to define an initial droplet distribution and an injection surface within the computational domain. To estimate the initial spray characteristics, the most widespread approach is to analyze the breakup process of the liquid sheet~\citep{Lin2003}.

% Linear stability analyses
The primary breakup process is driven by the growth of interfacial waves that eventually fragment the continuous liquid phase. The sheet corrugation is governed by the interplay between different phenomena including inertial effects, surface tension and viscous forces. Linear stability analysis (LSA) has been the standard tool for analyzing primary breakup since the pioneering works on plane liquid sheets~\citep{Squire1953, HagertyShea1955, DombrowskiJohns1963}. The formulation was later extended by~\citet{LiTankin1991} to incorporate viscous effects into the analysis. Extensive reviews on the evolution of this theoretical framework are available in the literature~\citep{LinReitz1998, Lin2003}. For the annular geometry relevant to airblast injectors, the capillary instability of an annular jet was first analyzed in \citet{MeyerWeihs1987}. Later on, \citet{chen2003axisymmetry} showed that for a viscous annular jet injected into a quiescent gas the axisymmetric mode remains the most unstable. Regarding the motion of the gas phase, \citet{Panchagnula1996} formulated the stability analysis for a swirling inviscid liquid sheet surrounded by axial air streams. Subsequent studies have progressively enriched the description of the surrounding gas flow: \citet{Liao2000AIAA} added swirl to both airstreams, \citet{IbrahimJog2006} examined the influence of the relative swirl strength and rotational direction of liquid and air, and \citet{Herrero2007} applied the same framework to the airblast atomization of polymer solutions. In these works the problem is reduced to an analytically derived dispersion relation that is solved numerically. This framework makes extensive parametric studies affordable, allowing the influence of the dimensionless groups that govern the stability problem to be analyzed at a fraction of the cost of direct simulations.

% Liquid phase viscosity
In most of these works, the effect of viscosity on the liquid and gaseous phases is neglected. Retaining the liquid viscosity makes the analytical development considerably more involved and only a handful of works have addressed it. For non-swirling annular sheets, viscous dispersion relations were derived in \citet{ShenLi1996, JeandelDumouchel1999}. In~\citet{Liao2001JPP}, the inviscid analysis by~\citet{Liao2000AIAA} was extended to account for viscous effects in the non-rotating liquid sheet. \citet{Herrero2007} retained both the liquid swirl and viscosity but the analysis is restricted to axisymmetric disturbances. For the planar geometry, \citet{hauke2001linear} formulated the problem with viscous liquid and viscous gas streams, including the base-flow boundary layers, and solved the resulting eigenvalue problem numerically for the sinuous mode. To the authors' best knowledge, the most complete treatment to date is that of \citet{Hui2021}, who formulated a three-dimensional LSA for a viscous annular sheet between two inviscid gas streams. The LSA problem is solved numerically, discretizing the equations over the liquid sheet. The gas phase solution is obtained analytically and coupled with the discretized problem through the interface conditions. 

% Research gap
Several works have considered atomization in axial configurations at realistic high Weber numbers, such as coaxial gas-liquid jets and planar mixing layers~\citep{LasherasHopfinger2000, MarmottantVillermaux2004, Villermaux2007, Matas2011}, or by restricting their analysis to axisymmetric perturbations in airblast configurations~\citep{Herrero2007}. However, it is well documented that swirl has a first-order impact on the breakup mechanism. It changes the dominant modes from axisymmetric to helical, and must therefore be accounted for to capture the relevant physics~\citep{Liao2001JPP, IbrahimJog2006, IbrahimJogJeng2006}. When considering non-axisymmetric swirling configurations representative of airblast atomizers, previous works have focused mainly on low Weber number regimes~\citep{Liao2001JPP, Hui2021}. These studies typically cover gas and liquid Weber numbers up to $\mathrm{We}_g\sim100$ and $\Wel\sim 1000$, respectively. As a consequence, the disturbance spectrum has only been explored over the first few azimuthal modes. By contrast, gas turbine airblast atomizers operate at substantially larger non-dimensional parameters. Their characteristic dimensions, liquid properties, and flow velocities yield liquid and gas Weber numbers in the range $O(10^3$--$10^4)$, and liquid Reynolds numbers of order $10^4$. To date, the primary breakup mechanisms of an annular swirling liquid sheet have not been studied through LSA at the Weber and Reynolds numbers representative of aeronautical combustion chambers. In this operating regime, the most-amplified axial and azimuthal wavenumbers can reach $O(10^3$--$10^4)$, far beyond the modal ranges explored in the aforementioned annular-sheet studies.

% Scope of the present analysis
In this work, we develop a linear stability analysis for a viscous swirling liquid sheet surrounded by swirling gas streams, a characteristic configuration of prefilming airblast atomizers. The model accounts for liquid viscosity, surface tension, and the rotation direction of each stream. We introduce a modal decomposition in the axial and azimuthal directions and solve the resulting stability equations numerically through radial discretization. Extending previous studies~\citep{Hui2021}, our approach discretizes the equations across all three flow regions. These regions comprise the inner gas, the annular liquid sheet, and the outer gas. This full-domain discretization allows us to impose arbitrary azimuthal velocity profiles in the gas streams and gives access to the whole eigenvalue spectrum and the corresponding eigenfunctions. We use this framework to study perturbation growth at high Weber numbers and analyze the role of liquid viscosity by comparing our results against the inviscid model from~\citet{Bassam, IbrahimJog2006}. To evaluate the inviscid dispersion relation at high Weber numbers, we develop a robust evaluation strategy at high axial and azimuthal wavenumbers. This strategy utilizes the uniform asymptotic expansions of Debye~\citep{Olver1974, DLMF}, rearranged so that all growing exponential terms cancel analytically. Finally, we combine the stability analysis with an energy budget to evaluate how the different physical mechanisms contribute to the growthrate of the two most unstable modes.

The remainder of the manuscript is organized as follows. Section~\ref{sec:formulation} develops the linear stability equations for the viscous case. Section~\ref{sec:numerical} describes the numerical method used to solve the discretized problem. Section~\ref{sec:dispersion} presents the inviscid dispersion relation and its bounded evaluation at large wavenumbers. In Sec.~\ref{sec:results}, the two methods are cross-validated in the inviscid limit and the influence of liquid viscosity is analyzed across the $(\We,\Rey)$ plane. Then, the structure of the two unstable modes is analyzed using an energy budget to evaluate the contribution of the different mechanisms driving the instability at different Weber and Reynolds numbers. Finally, Section~\ref{sec:conclusions} summarizes the conclusions and outlines directions for future work.

\section{Formulation}
\label{sec:formulation}
\begin{figure}[!t]
\centering
\includegraphics[width=1.0\textwidth]{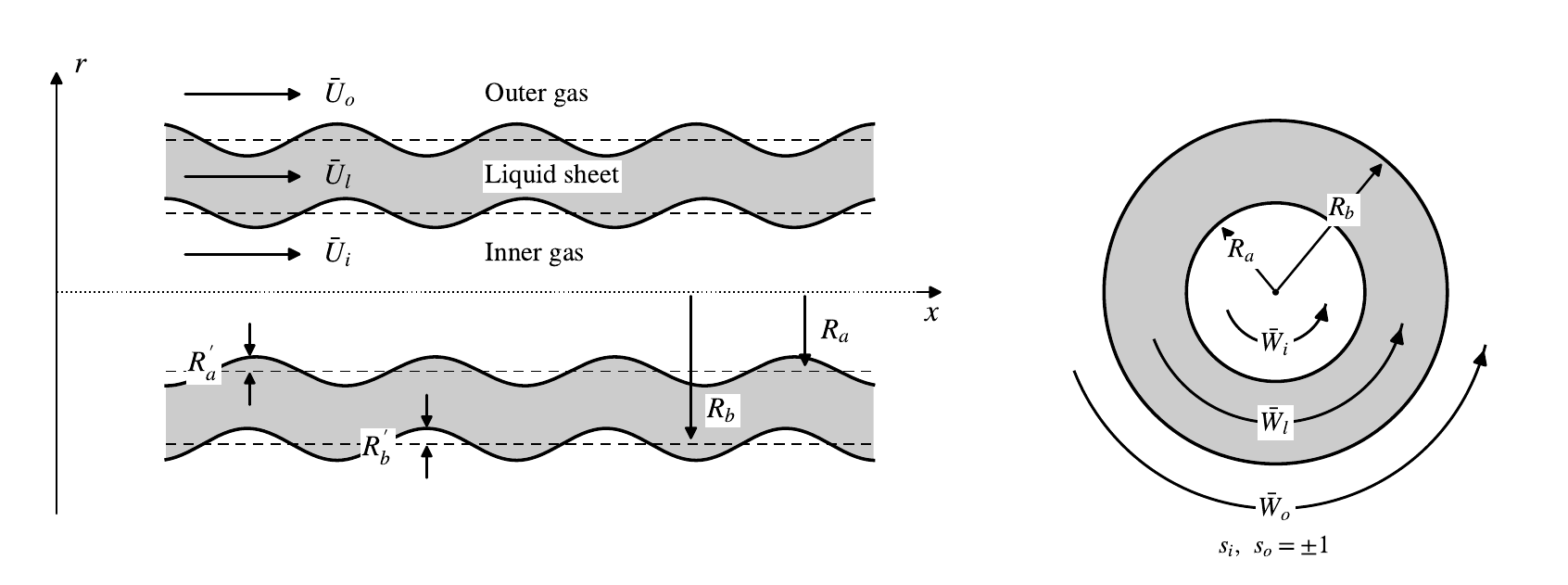}
\caption{Annular liquid sheet of inner radius $R_{a}$ and outer radius $R_{b}$, subject to inner and outer swirling gas streams. The azimuthal velocity of the inner gas corresponds to solid-body rotation and those of the sheet and the outer gas to free vortices; $R_{a}'$ and $R_{b}'$ denote the displacements of the two interfaces.}
\label{fig:schematic}
\end{figure}

The configuration considered is that of a prefilming airblast atomizer immediately downstream of the atomizing lip, as sketched in Fig.~\ref{fig:schematic}. It consists of three coaxial streams: an annular liquid sheet, confined radially between the inner $r=R_{a}$ and the outer $r=R_{b}$ interfaces which define the radius ratio $h =  R_a/R_b<1$, and two gas streams that surround it. The liquid is treated as a Newtonian viscous fluid of constant density $\rho_{l}$, dynamic viscosity $\mu_{l}$ and surface tension $\sigma$. The two gaseous streams, inner and outer, of densities $\rho_{i}$ and $\rho_{o}$, are here considered inviscid and incompressible. The sheet is assumed to remain straight in the undisturbed state right after injection, so that the two zeroth-order interfaces are cylindrical and the base flow remains independent of the axial coordinate, steady and axisymmetric. This is the usual approximation in the near-field region where primary breakup occurs, over which the sheet has not yet developed an appreciable conical opening.

The following linear stability analysis describes the initial growth of disturbances in the liquid-gas interface. To this end, every flow variable $\Phi$ is decomposed into a base-flow contribution $\bar \Phi$ and a small-amplitude disturbance $\Phi'$,
\begin{equation}
\Phi_{j}(x,r,\theta,t) = \bar \Phi_{j}(r) + \Phi_{j}'(x,r,\theta,t), \qquad  {\rm where} \qquad \Phi \in \{U, V, W, P\},
\label{eq:decomposition}
\end{equation}
with the subscript $j = i,\,l,\,o$ denoting the variables for inner gas, liquid and outer gas streams respectively, so that the axial $U_{j}=\bar U_{j}+U_{j}'$, radial $V_{j}=V_{j}'$, and azimuthal $W_{j}=\bar W_{j}+W_{j}'$ speed components, and pressure $P_{j}=\bar P_{j}+P_{j}'$ are defined through the whole domain. Since the base state is independent of $x$, $\theta$ and $t$, the disturbances admit a normal-mode representation, $\Phi_{j}'(x,r,\theta,t)  = \hat \Phi_{j}(r)\, \exp[\mathrm{i}(kx + n\theta - \omega t)]$, in which $\hat \Phi_{j}(r)$ is the radial amplitude of the perturbation, $\mathrm{i}$ is the imaginary unit, $k$ is the axial wavenumber (a real number in the temporal formulation adopted here), and $n$ is the azimuthal wavenumber (restricted to integer values owing to periodicity in the azimuthal angle $\theta$). The temporal frequency $\omega=\omega_{r}+\mathrm{i}\,\omega_{i}$ is a complex variable whose real part yields the oscillation frequency of the disturbance and its imaginary part establishes the growthrate. The mode is unstable when $\omega_{i}>0$ and the disturbance with the largest $\omega_{i}$ over the $(k,n)$ parametric space is expected to drive the breakup of the sheet. In what follows, the most unstable combination of $(k^\star,n^\star)$ with growthrate $\omega_i^\star$ is referred to as the dominant mode. 

The axial component of the base-flow velocity $\bar{U}$ is considered uniform in each stream, with zero radial velocity component $\bar{V}$, so that the only radial structure of the base state resides in the azimuthal velocity component $\bar{W}$ and in the pressure distribution,
\begin{equation}
\bar U_{j} = \mathrm{const}, \qquad \bar V_{j} = 0, \qquad \bar W_{j} = \bar W_{j}(r), \qquad \bar P_{j} = \bar P_{j}(r), \qquad {\rm with} \quad j=i,\,l,\,o.
\label{eq:baseflow}
\end{equation}

The specific azimuthal velocity distributions are prescribed as solid-body rotation of angular velocity $\Omega$ in the inner gas $\bar W_{i}(r) = \Omega\,r$, and free-vortex profiles of strengths $A_{l}$ and $A_{o}$ in the liquid sheet and in the outer gas, respectively. Then, we can write $ \bar W_{l}(r) = {A_{l}}/{r}$ and $ \bar W_{o}(r) = {A_{o}}/{r}$, whose strengths set the circulation about any contour $\mathcal{C}_{r}$ enclosing the axis,
\begin{equation}
\Gamma_j = \oint_{\mathcal{C}_r} \bar{\boldsymbol{u}}_j \cdot \mathrm{d}\boldsymbol{\ell} = 2\pi r\,\bar W_j(r) = 2\pi A_j, \qquad j=l,\,o,
\label{eq:vortex_circulation}
\end{equation}
independently of the radius $r$ at which the contour is taken. These distributions, adopted in previous studies \citep{Liao2001JPP,Herrero2007, IbrahimJog2006, Bassam}, are consistent with the measured radial distribution of the swirl component inside combustion chambers fitted with prefilming airblast atomizers \citep{BeerChigier1972, Lefebvre1983, GuptaLilleySyred1984, RizkMongia1991}. The azimuthal velocity of each stream is written as $\bar W_{j}(r) = s_{j}\left|\bar W_{j}(r)\right|$, with $s_{j} = \pm 1$. The value $s_{j}=+1$ denotes rotation in the direction of increasing $\theta$ and $s_{j}=-1$ the contrary. Without loss of generality, the liquid sheet is taken as the reference, $s_{l}=+1$, so that $s_{i}$ and $s_{o}$ indicate whether each gas stream co-rotates or counter-rotates with respect to the fuel sheet. Carrying these signs explicitly is necessary to retain the information on rotation direction in the following. Additionally, the mean pressure distribution in each region follows radial equilibrium with the centrifugal acceleration, $\mathrm{d}\bar P_{j}/\mathrm{d}r = \rho_j \bar W_{j}^{2}/r$. Accordingly, the flow disturbances are written in the normal mode approach,
\begin{equation}
\left\{U_{j}',\,V_{j}',\,W_{j}',\,P_{j}',\,R_{m}'\right\} = \left\{\hat U_{j}(r),\,\hat V_{j}(r),\,\hat W_{j}(r),\, \hat P_{j}(r),\,\hat R_{m}\right\} \exp\!\left[\mathrm{i}\left(kx + n\theta - \omega t\right)\right],
\label{eq:ansatz_vars}
\end{equation}
with velocity and pressure perturbations for $j=i,o,l$, and the displacements of the two interfaces, with $m=a,b$ for the perturbed positions of the inner $r=R_{a}+R'_{a}$ and outer $r=R_{b}+R'_{b}$ interface, respectively. These displacements are retained as separate unknowns, so that no assumption is made a priori regarding their relative amplitude or phase. The character of the mode, and whether the disturbance is localized at one or both interfaces, emerges from the solution.

\subsection{Characteristic scales}
\label{sec:nondim}

The liquid stream properties are taken as reference for the mathematical formulation, namely $\rho_{l}$ for density, $\mu_{l}$ for viscosity, and $U_{l}$ for velocity, such that lower case components denote dimensionless variables $\phi_j = \bar \phi_j + \phi_j' =  \Phi_j/\Phi_{\rm ref}$. In particular, we define the dimensionless speed components $u_j = U_j/U_l$, $v_j =  V_j/U_l$ and $w_j =  W_j/U_l$ and pressure $p_j = P_j/(\rho_l U_l^2)$ in each stream. Moreover, the outer radius $R_{b}$ is selected as characteristic length, and $R_{b}/U_{l}$ represents the typical flow time. Then, the dimensionless radial coordinate $\eta = r/R_b$,  wavenumber $\kappa = k R_b$ and frequency $\varpi = \omega R_b/U_l$ are introduced, while the azimuthal wavenumber $n$ and the rotation indices $s_{i}$, $s_{o}$ are already dimensionless.

The emerging governing parameter is the axial Weber number associated with the liquid sheet $\Wel = {\rho_{l}U_{l}^{2}R_{b}}/{\sigma}$, which relates the axial component of the liquid-flow inertia with the surface tension of the liquid film. An appropriate identification of the parametric space yields additional values that confront the inertia of each other stream to the characteristic surface-tension scale, $\Wei = {\rho_{i}U_{i}^{2}R_{b}}/{\sigma}$, and $\Weo = {\rho_{o}U_{o}^{2}R_{b}}/{\sigma}$, for the inner and outer gas streams respectively. In turn, the swirl Weber numbers, built on the corresponding azimuthal components of the stream momentum are $\Wesl = {\rho_{l}A_{l}^{2}}/{\sigma R_{b}}$ for the liquid phase, and $\Wesi = {\rho_{i}\Omega^{2}R_{b}^{3}}/{\sigma}$ and $\Weso = {\rho_{o}A_{o}^{2}}/{\sigma R_{b}}$ for the inner and outer gas streams. Note that the inner-gas swirl Weber number is defined in terms of the angular velocity $\Omega$, consistently with the solid-body velocity distribution, whereas those of the sheet and the outer gas are defined in terms of the vortex strengths $A_{l}$ and $A_{o}$.

In addition, the ratios of swirl-to-axial flow inertia, through the defined Weber numbers, read, 
\begin{equation}
S_{l} = \sqrt{\frac{\Wesl}{\Wel}}, \qquad S_{o} = \sqrt{\frac{\Weso}{g_{o}\Wel}}, \qquad S_{i} = \sqrt{\frac{\Wesi}{g_{i}\Wel}},
\label{eq:swirl_params}
\end{equation}
where use has been made of the gas-to-liquid density ratios, $g_i = \rho_i/\rho_l$ and $g_o = \rho_o/\rho_l$. Finally, the gas streams are assumed inviscid, corresponding to the high-Reynolds-number limit $\mathrm{Re}_{i}\sim\mathrm{Re}_{o}\gg 1$, while the liquid Reynolds number $\mathrm{Re}_{l} = {\rho_{l}U_{l}R_{b}}/{\mu_{l}}$ is retained. Hereafter, we shall consider the simplified notation $\Rey\equiv\mathrm{Re}_{l}$.

\subsection{Linearized perturbation equations and boundary conditions}\label{sec:disturbance_eqs}
Substituting Eq.~\eqref{eq:ansatz_vars} into the dimensionless governing equations of the three flow regions renders the linearized problem describing the dynamics of a viscous annular liquid sheet. First, continuity equations for the liquid sheet, the inner and outer gas streams read,
\begin{equation}
\mathrm{i}\,\kappa\, \hat u_j+\frac{d \hat v_j}{d\eta}+\frac{ \hat v_j}{\eta} +\frac{\mathrm{i}\,n}{\eta} \hat w_j=0, \quad {\rm with} \quad j = l,\,i,\,o.
\label{eq:cont_3stream}
\end{equation}
Moreover, momentum conservation for the perturbation problem of the co-flowing streams can be written as,
\begin{equation}
\varpi\,\hat u_j = \left( \kappa\sqrt{\frac{ {\rm We}_j}{g_j {\rm We}_l}} +\frac{n s_j |\bar w_j|}{\eta} \right) \hat u_j +\frac{\kappa}{g_j} \hat p_j +\left[ \frac{\mathrm{i}}{\rm Re} \left( \frac{d^2\hat u_j}{d\eta^2} +\frac{1}{\eta}\frac{d\hat u_j}{d\eta} -\kappa^2\hat u_j -\frac{n^2}{\eta^2}\hat u_j \right)\right]_{j=l} ,
\label{eq:momentum_axial_3streams}
\end{equation}
\begin{equation}
\begin{split}
\varpi\,\hat v_j = {} & \left( \kappa\sqrt{\frac{ {\rm We}_j}{g_j {\rm We}_l}} +\frac{n s_j |\bar w_j|}{\eta} \right) \hat v_j + 2 \mathrm{i} \frac{ s_j |\bar{w}_j|}{\eta}\hat{w}_j -\frac{\mathrm{i}}{g_j} \frac{d \hat p_j}{d\eta} \\
& +\left[ \frac{\mathrm{i}}{\rm Re} \left( \frac{d^2\hat v_j}{d\eta^2} +\frac{1}{\eta}\frac{d\hat v_j}{d\eta} -\kappa^2\hat v_j -\frac{n^2+1}{\eta^2}\hat v_j -\frac{2 \mathrm{i}n}{\eta^2}\hat w_j \right)\right]_{j=l} ,
\end{split}
\label{eq:momentum_radial_3streams}
\end{equation}
\begin{equation}
\begin{split}
\varpi\,\hat w_j = {} & \left( \kappa\sqrt{\frac{ {\rm We}_j}{g_j {\rm We}_l}} +\frac{n s_j |\bar w_j|}{\eta} \right) \hat w_j - \left[ 2 \mathrm{i} \frac{ s_j |\bar{w}_j|}{\eta}\hat{v}_j\right]_{j=i} + \frac{n}{g_j \eta} \hat p_j \\
& +\left[ \frac{\mathrm{i}}{\rm Re} \left( \frac{d^2\hat w_j}{d\eta^2} +\frac{1}{\eta}\frac{d\hat w_j}{d\eta} -\kappa^2\hat w_j -\frac{n^2+1}{\eta^2}\hat w_j +\frac{2\mathrm{i}n}{\eta^2}\hat v_j \right)\right]_{j=l} ,
\end{split}
\label{eq:momentum_azimuthal_3streams}
\end{equation}
for the axial, radial and azimuthal components with $j= l,\, i ,\,o$, and $s_l=g_l = 1$. Note that through the definitions of swirl-to-axial Weber number ratios $S_j$, the dimensionless base-flow azimuthal velocities are $\bar w_l = A_l /( r\, U_l) = S_{l}/ \eta$ in the liquid sheet, $\bar w_{o} = A_o/(r\, U_l) = S_{o}/\eta$ in the outer gas and  $\bar w_i = \Omega r/U_l =  \eta\,S_{i}$ in the inner gas. Moreover, the rightmost terms capturing viscous effects are only included in the liquid stream, $j=l$. 

The set of equations is solved for the perturbations $\hat{u}_j$, $\hat{v}_j$, $\hat{w}_j$ and $\hat{p}_j$ subject to the following boundary conditions. First, far-field decaying conditions are imposed at the outermost boundary over the outer gas stream,
\begin{equation}
\hat u_o,\;\hat v_o,\;\hat w_o,\;\hat p_o \;\longrightarrow\; 0, \quad {\rm as} \quad \eta\rightarrow\infty,
\label{eq:farfield}
\end{equation}
together with the regularity conditions at the axis, $\eta=0$, in the inner gas region~\citep{douglas2021nonlinear, boyd2001chebyshev},
\begin{equation}
\begin{aligned}
n=0:&\qquad \frac{d \hat u_i}{d \eta}=\hat v_i=\hat w_i=\frac{d \hat p_i}{d \eta}=0,\\
|n|=1:&\qquad \hat u_i=\hat p_i=0,\qquad \hat v_i+\mathrm{i}\,n\,\hat w_i=0,\qquad \frac{d \hat v_i}{d \eta}=0,\\
|n|\geq2:&\qquad \hat u_i=\hat v_i=\hat w_i=\hat p_i=0.
\end{aligned}
\label{eq:axis_regularity}
\end{equation}

In addition, one should impose kinematic boundary conditions at the outer interface \(\eta=1\), where the surface position involves a perturbation $\eta_b = 1 + R_b'/R_b  = 1+ \hat\eta_b \exp[\mathrm{i}(k x + n \theta - \omega t)]$, with $\hat{\eta}_b$ unknown, 
\begin{equation}
\varpi\,\hat\eta_b = \left( \kappa\sqrt{\frac{{\rm We}_o}{g_o {\rm We}_l}} + n s_o S_o \right)\hat\eta_b +\mathrm{i}\,\hat v_o(\eta=1) = \left( \kappa +n S_l \right)\hat\eta_b +\mathrm{i}\,\hat v_l(\eta=1).
\label{eq:kin_liq_nd_swirl_liq}
\end{equation}

At the inner interface, \(\eta =h = R_a/R_b\), the surface position is $\eta_a = h + R_a'/R_b  = h + \hat\eta_a \exp[\mathrm{i}(k x + n \theta - \omega t)]$, with $\hat{\eta}_a$ also obtained as part of the solution, 
\begin{equation}
\varpi\,\hat\eta_a = \left( \kappa\sqrt{\frac{{\rm We}_i}{g_i {\rm We}_l}}+n s_i S_i \right)\hat\eta_a +\mathrm{i}\,\hat v_i(\eta=h) = \left( \kappa +\frac{n S_l}{h^2} \right)\hat\eta_a +\mathrm{i}\,\hat v_l(\eta=h).
\label{eq:kin_liq_nd_swirl_liq_inner}
\end{equation}

Furthermore, dynamic boundary conditions involve normal stress balance at the outer interface \(\eta=1\),
\begin{equation}
\hat p_l(1)-\hat p_o(1) -\frac{2}{\rm Re}\left(\frac{d\hat v_l}{d\eta}\right)_{\eta=1} -\frac{4\,\mathrm{i}\,n\,S_l}{\rm Re}\,\hat\eta_b +\frac{1}{{\rm We}_l} \left[ {\rm We}_{sl}- {\rm We}_{so}-\kappa^2+(1-n^2) \right]\hat\eta_b =0,
\label{eq:dyn_o_nd_swirl_liq}
\end{equation}
and normal stress condition at the inner interface \(\eta=h\),
\begin{equation}
\hat p_i(h)-\hat p_l(h) +\frac{2}{\rm Re}\left(\frac{d\hat v_l}{d\eta}\right)_{\eta=h} +\frac{4\,\mathrm{i}\,n\,S_l}{{\rm Re}\,h^3}\,\hat\eta_a +\frac{1}{{\rm We}_l} \left[ h\,{\rm We}_{si}-\frac{{\rm We}_{sl}}{h^3}-\kappa^2+\frac{1-n^2}{h^2} \right]\hat\eta_a =0.
\label{eq:dyn_i_nd_swirl_liq}
\end{equation}
Finally, tangential-axial and tangential-azimuthal dynamic conditions represent the shear stress at both interfaces located at $\eta=1$ and $\eta=h$,
\begin{equation}
\left(\frac{d\hat u_l}{d\eta}\right)_{\eta=1} +\mathrm{i}\kappa\,\hat v_l(1)=0 ,\qquad {\rm and} \qquad \left(\frac{d\hat u_l}{d\eta}\right)_{\eta=h} +\mathrm{i}\kappa\,\hat v_l(h)=0,
\label{eq:taux_i_nd_swirl_liq}
\end{equation}
\begin{equation}
\left(\frac{d\hat w_l}{d\eta}\right)_{\eta=1} -\hat w_l(1) +\mathrm{i} n\,\hat v_l(1) +4 S_l\,\hat\eta_b=0, \qquad {\rm and} \qquad \left(\frac{d\hat w_l}{d\eta}\right)_{\eta=h} -\frac{1}{h}\hat w_l(h) +\frac{\mathrm{i}n}{h}\hat v_l(h) +\frac{4 S_l}{h^3}\hat\eta_a=0.
\label{eq:tau_theta_i_nd_swirl_liq}
\end{equation}
The eigenvalues and eigenfunctions for a parametric set of the present linearized perturbation problem are not available in analytical form. However, computational approaches can be used to produce the solution. 

\section{Numerical method}
\label{sec:numerical}

The normal-mode representation of Eq.~\eqref{eq:ansatz_vars} removes the explicit dependence on $x$, $\theta$ and $t$. As a result, the linearized equations in the three flow regions reduce to a system of ordinary differential equations in the radial coordinate $\eta$, where $\varpi$ appears as a parameter. This system defines a stability problem that can be solved numerically by discretizing the equations of each flow region in the radial direction. 

In the discretized problem, the far-field boundary condition at $\eta\rightarrow\infty$ must be imposed at a finite distance from the interface, $\delta_o$. From the analytical solution of the inviscid problem~\citep{IbrahimJog2006}, it is known that flow perturbations decay exponentially with the distance to the liquid-gas interface. This information can be used to select the dimensions of the computational domain and the number of grid points in an efficient way. The outer gas is discretized between $\eta=1$ and $\eta=1+\delta_{o}$ where $\delta_o$ is computed as,
\begin{equation}
\delta_{o} = c\,\frac{\ln(1/G)}{\bar K_{o}}, \qquad {\rm with}  \qquad \bar K_{o} = \left(\kappa^{2} + n^{2}\right)^{1/2}.
\label{eq:truncation_outer}
\end{equation}
In Eq.~\eqref{eq:truncation_outer}, $G=0.01$ is the expected decay fraction of the perturbation amplitude at the end of the domain and $c=2.5$ is a safety factor. In the inner gas region, the domain extends between $\eta=h - \delta_i$ and $\eta=h$, where $\delta_i$ is defined in a similar fashion as for the outer zone. We impose homogeneous Dirichlet boundary conditions at $\eta=h-\delta_i$ unless the computational domain reaches the axis, $\delta_i=h$. In that case, we apply the regularity conditions of Eq.~\eqref{eq:axis_regularity} at $\eta=0$.

To ensure that the sharp gradients at the interfaces are well resolved, we place the first grid point at a distance $\Delta\eta_o$ from the outer interface, with $\Delta\eta_o$ given by,
\begin{equation}
\Delta\eta_{o} = \frac{\ln(1/G_{g,o})}{\bar K_{o}}.
\label{eq:first_spacing_outer}
\end{equation}
Here, $G_{g,o}=0.98$ is the expected amplitude decay at the first grid point. Using a geometric distribution of points in the outer gas region the grid-point coordinates are given by,
\begin{equation}
\eta_{o,\,q} = \left(1+\delta_{o}\right)^{q/(N_{o}-1)}, \qquad q = 0,\ldots,N_{o}-1,
\label{eq:geometric}
\end{equation}
which allows us to compute the grid resolution in the outer gas region from $\delta_o$ and $\Delta\eta_o$,
\begin{equation}
N_o=1  + \frac{\ln (1 + \delta_o)}{\ln(1 +  \Delta\eta_o)}.
\end{equation}
An equivalent procedure is used to set the number of grid points in the inner gas region, $N_i$. In the liquid sheet, a Chebyshev grid is used,
\begin{equation}
\eta_{l,\,q} = \frac{1+h}{2} - \frac{1-h}{2}\,\cos\!\left(\frac{\pi q}{N_{l}-1}\right), \qquad q = 0,\ldots,N_{l}-1,
\label{eq:chebyshev}
\end{equation}
which clusters points near both endpoints of the interval $\eta_{l}\in[h,1]$. In the liquid sheet, the number of grid points, $N_l$, is varied with the flow parameters to resolve the sharp gradients near the interfaces.  Using these computational grids, the first and second order differential operators are discretized using fourth-order finite differences. The stencil order is preserved at the domain edges by using non-centered schemes~\citep{findiff}.

Upon discretization, the stability analysis is transformed into a  generalized eigenvalue problem of the form,
\begin{equation}
\varpi\,\mathbf{L}\,\boldsymbol{\hat{\phi}} = \mathbf{R}\,\boldsymbol{\hat{\phi}},
\label{eq:matrix_gevp_nd_swirl_liq}
\end{equation}
where $\varpi$ is the eigenvalue and $\boldsymbol{\hat{\phi}}$ the corresponding eigenvector, which collects the discrete amplitudes of all perturbation variables including the single scalars $\hat \eta_a$ and $\hat \eta_b$,
\begin{equation}
\label{eq:state_vector}
    \boldsymbol{\hat{\phi}} = \begin{bmatrix} \hat{\boldsymbol{u}}_o,\, \hat{\boldsymbol{v}}_o,\, \hat{\boldsymbol{w}}_o,\, \hat{\boldsymbol{p}}_o,\, \hat{\eta}_b,\, \hat{\boldsymbol{u}}_l,\, \hat{\boldsymbol{v}}_l,\, \hat{\boldsymbol{w}}_l,\, \hat{\boldsymbol{p}}_l,\, \hat{\boldsymbol{u}}_i,\, \hat{\boldsymbol{v}}_i,\, \hat{\boldsymbol{w}}_i,\, \hat{\boldsymbol{p}}_i,\, \hat{\eta}_a \end{bmatrix}^{T}.
\end{equation}
The expressions for the left- and right-hand-side matrices of the generalized eigenvalue problem, $\mathbf{L}$ and $\mathbf{R}$, are given in \ref{app:matrices}. The far-field, kinematic and dynamic boundary conditions are imposed by replacing the differential equation at the corresponding row by the boundary condition expression. The matrices are assembled in sparse format using an in-house Python code~\citep{SciPy2020}. The structure of the equations yields a singular $\mathbf{L}$ matrix with some eigenvalues at infinity. For this reason, we use the implicitly restarted Arnoldi method of ARPACK~\citep{ARPACK} in shift-invert mode to solve the eigenvalue problem. The shift is taken from the solution of the inviscid problem with the same parameters obtained by solving the closed-form dispersion relation of Sec.~\ref{sec:dispersion}. 

\begin{figure}[!t]
\centering
\includegraphics[width=0.98\textwidth]{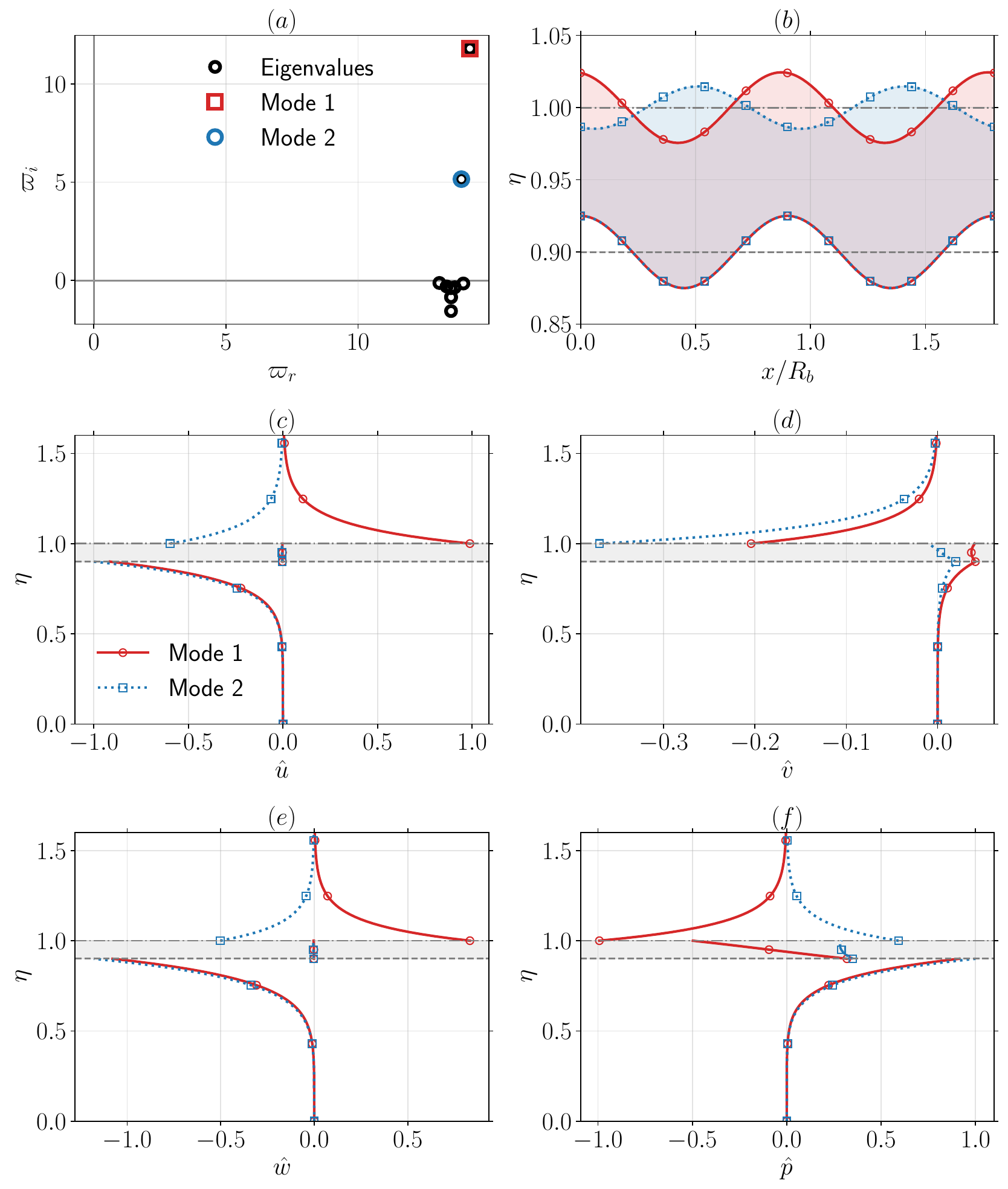}
\caption{Dominant mode at $\We=10$ and $\Rey=10^{4}$, $(\kappa^\star,n^\star)=(7.0,\,6)$. (a) Eigenvalue spectrum: the sinuous and the varicose modes are highlighted with a red square and a blue circle, respectively. (b) Sheet corrugation in the sinuous and varicose modes. (c)--(f) Radial variation of velocity and pressure perturbations  across the three flow regions. The shaded region represents the unperturbed liquid sheet.}
\label{fig:sample_sol}
\end{figure}

The solution of the eigenvalue problem yields the eigenvalue spectrum in the complex plane and the eigenfunctions for the velocity and pressure perturbations. Because sheet perturbations, $\hat{\eta}_a$ and $\hat{\eta}_b$, are part of the solution, both the sinuous and the varicose modes can be simultaneously computed for a given combination of wavenumbers and problem parameters. This fact is illustrated in Fig.~\ref{fig:sample_sol} where the eigenvalue spectrum is shown along with the velocity and pressure eigenfunctions for the sinuous and the varicose modes. The solution presented in Fig.~\ref{fig:sample_sol} is an example obtained numerically for the following combination of dimensionless parameters: the radius ratio is $h=0.9$; the Reynolds number is $\Rey=10^{4}$; all the Weber numbers are set to 10;  the three streams rotate in the same direction, $s_o=s_i=1$; and the density ratios are $g_o=g_i=10^{-3}$. It shows the eigenpairs at the wavenumber combination, $(\kappa^\star, n^\star)=(7.0,\,6)$, that yields the maximum growthrate.

First, in the eigenvalue spectrum of Fig.~\ref{fig:sample_sol}a, the imaginary part of the eigenvalue represents the growthrate of the mode and the real part corresponds to the oscillation frequency. There are two unstable modes: the sinuous mode, indicated with a red square, and the varicose mode, represented with a blue circle. The other eigenvalues have a negative imaginary part and are therefore stable. In Fig.~\ref{fig:sample_sol}b, the sheet deformations associated with the sinuous and the varicose modes are shown with red and blue lines, respectively. In the sinuous mode, the inner and outer interfaces are in phase whereas in the varicose mode they are in phase opposition. Figures~\ref{fig:sample_sol}c--f show the eigenfunctions of velocity and pressure in the three flow regions for the sinuous and varicose modes. The main difference between these two deformation modes is well illustrated by the pressure eigenfunctions in Fig.~\ref{fig:sample_sol}f. In the sinuous mode, the two sides of the liquid sheet respond oppositely: one interface, here the inner one, is compressed, while the other expands. In the varicose mode, both interfaces are compressed or expanded simultaneously, with the sign alternating over the oscillation cycle.

\section{Inviscid dispersion relation and its robust evaluation}
\label{sec:dispersion}
At very high Reynolds numbers, the viscous terms in the liquid phase vanish and we recover the inviscid stability problem solved by~\citet{IbrahimJog2006, Bassam}. The solution of the inviscid problem is used here for two purposes: to validate the numerical solution at very high Reynolds numbers and to compute the initial guess for the viscous eigenvalue problem, $(\kappa_{0},n_{0},\varpi_{0})$.  In the inviscid problem, the solution for the velocity and pressure perturbations is expressed in terms of the modified Bessel functions of first and second kind, $I_n$ and $K_n$. Then, the inviscid equations admit a closed-form expression for the dispersion relation,
\begin{equation}
\Gamma(\varpi;\kappa,n) = P_{4}(\varpi) - g_{i}\,     \frac{\widetilde P_{4}(\varpi)\,(c_{4}-\varpi)}          {c_{16}+(c_{4}-\varpi)\sqrt{\zeta}\;           \Lambda_{n}\!\bigl(h\kappa\sqrt{\zeta}\bigr)} = 0,
\label{eq:dispersion}
\end{equation}
with
\begin{gather}
\zeta = 1-\frac{c_{5}}{(c_{4}-\varpi)^{2}}, \qquad \Lambda_{n}(h\kappa\sqrt{\zeta})=\frac{I_{n}'(h\kappa\sqrt{\zeta})}{I_{n}(h\kappa\sqrt{\zeta})}\\
P_{4} = c_{7}\varpi^{4}+c_{8}\varpi^{3}+c_{9}\varpi^{2}+c_{10}\varpi+c_{11}, \qquad \widetilde P_{4} = -c_{1}\varpi^{4}+c_{12}\varpi^{3}+c_{13}\varpi^{2} +c_{14}\varpi+c_{15}.
\label{eq:k1_zeta}
\end{gather}
As a result, these modified Bessel functions appear in the definition of coefficients $c_{1},\ldots,c_{16}$, whose expressions are given in \ref{app:coeffs}. In particular, these coefficients depend on five combinations of the modified Bessel functions, evaluated at $\kappa h$ and $\kappa$,
\begin{gather}
G_{n} = \frac{K_{n}(\kappa)}{K_{n}'(\kappa)}, \qquad B_{n} = \frac{I_{n}'(\kappa h)K_{n}(\kappa)-K_{n}'(\kappa h)I_{n}(\kappa)}{D_{n}}, \qquad C_{n} = \frac{I_{n}'(\kappa)K_{n}(\kappa h)-K_{n}'(\kappa)I_{n}(\kappa h)}{D_{n}},
\label{eq:GBC_def}\\
S_{n} = \frac{1}{\kappa\,D_{n}}, \qquad Q_{n} = -\frac{1}{\kappa h\,D_{n}},
\label{eq:SQ_def}
\end{gather}
with,
\begin{align}
D_{n} = I_{n}'(\kappa h)K_{n}'(\kappa)-K_{n}'(\kappa h)I_{n}'(\kappa).
\label{eq:D_def}
\end{align}

At large Weber numbers, the maximum growthrate $\varpi_i^\star$ occurs at high values of the axial and azimuthal wavenumbers, $\kappa^\star \sim n^\star \gg1$. These dominant wavenumbers set the argument and the order of the modified Bessel functions. Although all the combinations in Eqs.~\eqref{eq:GBC_def}--\eqref{eq:SQ_def} remain bounded, the individual elemental functions that form them do not. As the argument grows, $I_n$ grows exponentially and $K_n$ decays exponentially. When the order, $n$, increases, the opposite happens at a factorial rate. Each combination is therefore a ratio of products where a very large factor is balanced by a very small one. When these factors fall outside the range of double precision, they are returned numerically as overflow or underflow, and the combination evaluates to an undefined quotient even though its actual value is bounded. This computational issue prevents the analytical dispersion relation of inviscid flow from being used at large Weber numbers.

To circumvent this problem, we have developed a numerical strategy to evaluate the dispersion relation avoiding overflow in standard double-precision arithmetic. The solution to the overflow problem distinguishes two cases depending on the values of the argument, $\kappa h$, and the order, $n$. In the first case, Eqs.~\eqref{eq:GBC_def}--\eqref{eq:SQ_def} are rewritten in terms of the exponentially scaled Bessel functions $\widetilde I_n(\xi) = e^{-\xi}I_n(\xi)$ and $\widetilde K_n(\xi) = e^{\xi}K_n(\xi)$. This scaling cancels the exponential growth associated with large values of the argument, $\xi$, and thus eliminates overflow at large axial wavenumbers, $\kappa$. The complete mathematical development is provided in \ref{app:scaled}. 

However, this exponential substitution does not remove the factorial growth associated with large azimuthal orders,~$n$. The exponentially scaled functions, $\widetilde{I}_n$ and $\widetilde{K}_n$, still behave as $e^{\mp n\varphi(z)}$, where,
\begin{equation}
\varphi(z) = z - \mathcal{J}(z), \qquad \mathcal{J}(z) = \sqrt{1+z^{2}} + \ln\!\left[\frac{z}{1+\sqrt{1+z^{2}}}\right], \qquad {\rm with} \qquad z = \frac{\xi}{n}.
\label{eq:eta}
\end{equation}
Here, $\xi$ denotes the argument of the modified Bessel function. Consequently, even if the Bessel terms from Eqs.~\eqref{eq:GBC_def}--\eqref{eq:SQ_def} are rewritten in terms of the exponentially scaled Bessel functions, overflow still occurs at sufficiently high $n \varphi(z)$. Given that $\varphi (z)$ decreases with $z$, the overflow limit is controlled by the inner-interface argument, $\xi = \kappa h$, and can be expressed as,
\begin{equation}
\chi(n,\kappa h) = n\,\varphi\!\left(\frac{\kappa h}{n}\right)=\chi_c\simeq 700.
\label{eq:chi}
\end{equation}

When $\chi(n,\kappa h)>\chi_c$, the Bessel terms from Eqs.~\eqref{eq:GBC_def}--\eqref{eq:SQ_def} are evaluated using the uniform, large-order Debye asymptotic expansions for $I_n$, $K_n$ and their derivatives~\citep{DLMF, Olver1974}. Substituting these expansions into Eqs.~\eqref{eq:GBC_def}--\eqref{eq:SQ_def} cancels all $e^{\pm n\mathcal{J}}$ factors analytically, preventing overflow for any $(\kappa, n)$. The mathematical development for this case is detailed in \ref{app:uniform}. However, it should be noted that the accuracy of the truncated asymptotic series decreases at low values of the azimuthal mode,~$n$. Therefore, this evaluation route is only applied at $\chi>\chi_c$, where, conversely, the exponentially scaled route fails. We can define a switching criterion between the two evaluation methods based on the overflow limit for the exponentially scaled modified Bessel functions, $\chi_c$. Then, the series truncation order is set to $N_D=3$, \textit{i.e.} we retain the series terms up to $1/n^3$, to obtain good accuracy close to $\chi=\chi_c$. 

Finally, the dispersion relation in Eq.~\eqref{eq:dispersion} also involves the term $\Lambda_n$ evaluated at the complex argument $h\kappa\sqrt{\zeta}$, which cannot be scaled by a real exponential. At moderate $|h\kappa \sqrt{\zeta}|$, it is evaluated as $\Lambda_{n}(h\kappa \sqrt{\zeta})=n/(h\kappa \sqrt{\zeta})+I_{n+1}(h\kappa \sqrt{\zeta})/I_{n}(h\kappa \sqrt{\zeta})$ from the continued fraction for $I_{n+1}/I_{n}$ by the modified Lentz algorithm. For large orders, we use the complex-argument form $\Lambda_{n}(nz)\simeq(\sqrt{1+z^{2}}/z)\,\mathcal S_{I'}/\mathcal S_{I}$, with $\mathcal S_{I}$ and $\mathcal S_{I'}$ the Debye correction series defined in Eq.~\eqref{eq:series} of \ref{app:uniform}.

\begin{figure}[!t]
\centering
\includegraphics[width=\textwidth]{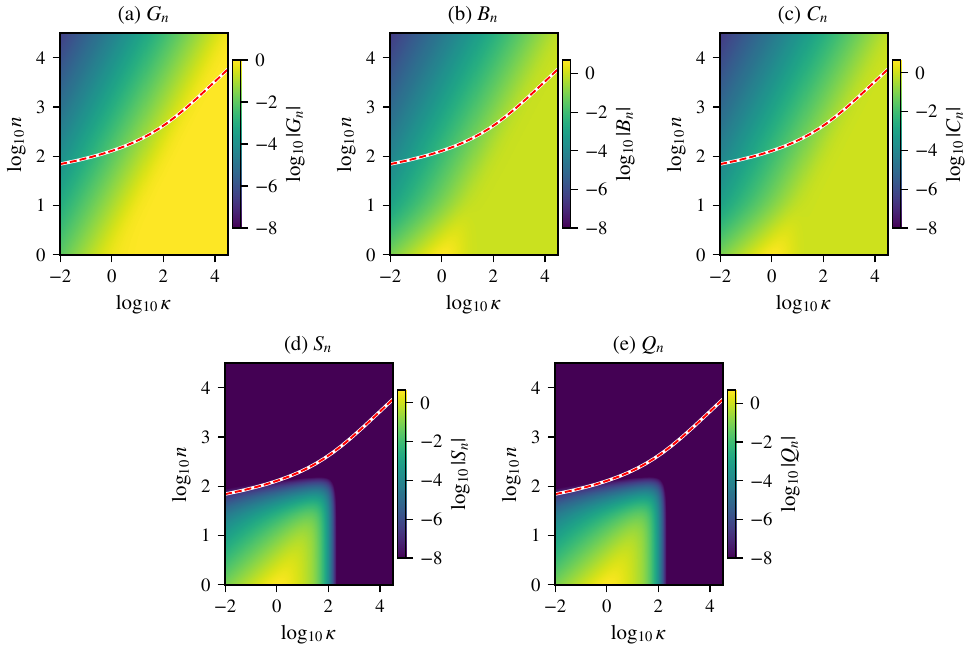}
\caption{Hybrid evaluation of the Bessel combinations for $h=0.9$. (a)--(e) show $\log_{10}|G_{n}|$, $\log_{10}|B_{n}|$, $\log_{10}|C_{n}|$, $\log_{10}|S_{n}|$ and $\log_{10}|Q_{n}|$ over the $(\kappa,n)$ plane. The red dashed line is the switching boundary $\chi=\chi_c$ between the exponentially scaled route (below) and the uniform asymptotic route (above).}
\label{fig:terms_maps}
\end{figure}

This hybrid method to evaluate the modified Bessel function terms prevents overflow across the $(\kappa, n)$ plane. In Fig.~\ref{fig:terms_maps}, the value of the five Bessel terms from Eqs.~\eqref{eq:GBC_def}--\eqref{eq:SQ_def} is shown over more than four decades in $\kappa$ and $n$, for a characteristic radius ratio $h=0.9$. The switching criterion between one evaluation method and the other is indicated with a red dashed line: below this curve, the exponentially scaled route from \ref{app:scaled} is used; above this limit the asymptotic expansion method from \ref{app:uniform} is applied. It should be noted that the hybrid approach presented here shows a perfectly continuous map that can be used to obtain a smooth evaluation of the inviscid dispersion relation at any modal range $(\kappa, n)$.

\section{Results and discussion}
\label{sec:results}

The linear stability problem of Sec.~\ref{sec:formulation} is governed by twelve dimensionless groups: $h$, $s_i$, $s_o$, $g_i$, $g_o$, $\Wei$, $\Weo$, $\Wesi$, $\Weso$, $\Wel$, $\Wesl$ and $\Rey$. This is a very large parametric space and it is not the objective of the present work to explore it exhaustively. Instead, we focus on what the present work adds to previous studies. The LSA presented in Sec.~\ref{sec:formulation} incorporates the viscosity of the liquid phase. The three flow regions are discretized and the interface displacements, $\hat\eta_a$ and $\hat\eta_b$, are part of the solution. This allows us to analyze the structure of the eigenfunctions and their evolution across the parametric space. Furthermore, the evaluation strategy of the dispersion relation and the numerical method allow us to analyze the stability at large Weber numbers. 

Large Weber numbers are of interest because they correspond to the typical operating conditions of airblast atomizers in a combustion chamber. With air velocities of $50$--$100\,\mathrm{m/s}$, gas densities from about $1\,\mathrm{kg/m^{3}}$ at atmospheric conditions to a few $\mathrm{kg/m^{3}}$ at combustor pressures and temperatures~\citep{Volz2017,Schober2002,Brandt1998}, sheet radii of $5$--$10\,\mathrm{mm}$ and the surface tension of kerosene, $\sigma\approx0.025\,\mathrm{N/m}$~\citep{Kannaiyan2024,Jin2021}, the gas Weber number based on the outer radius, $\Weo=\rho_oU_o^{2}R_b/\sigma$, is of order $10^{3}$--$10^{4}$.

In what follows, the geometry and the gas streams are fixed to the parametric set $h=0.9$, $g_i=g_o=10^{-3}$ and $s_i=s_o=1$. The radius ratio $h=0.9$ is taken as a representative value for thin sheets in airblast atomizers and has been considered in previous theoretical studies of annular-sheet instability~\citep{Panchagnula1996, Liao2001JPP}.  The density ratio $g_i=g_o=10^{-3}$ is the characteristic  order of magnitude of the gas-to-liquid density ratio at atmospheric conditions. Finally, the analysis is restricted to co-rotating streams, $s_i=s_o=1$, for two reasons. First, previous studies show that co-rotating streams maximize the perturbation growthrate~\citep{IbrahimJog2006, Bassam}. Second, counter-rotating streams reduce the overall swirl number of the jet, which undermines the purpose of swirl in a fuel injector: creating a robust recirculation zone downstream of the nozzle that stabilizes the flame. A global Weber number, $\We$, is introduced, and all the Weber numbers of the problem are set equal to it, $\Wel=\Wesl=\Wei=\Weo=\Wesi=\Weso=\We$. Setting $\Wei=\Wesi$ and $\Weo=\Weso$ corresponds to gas swirl angles of $45^\circ$, a typical value used in airblast atomizers~\citep{Levy2005,Liang2022}. Likewise, $\Wel=\Wesl$ corresponds to a $45^\circ$ swirl of the liquid sheet, and $\Wel=\Weo$ to equal momentum fluxes of the liquid and the outer gas, $\rho_lU_l^{2}=\rho_oU_o^{2}$. Therefore, increasing the Weber number is equivalent to increasing the velocities of the three streams together, at fixed swirl angles and momentum-flux ratios.

Fixing the parameters in this way leaves many combinations outside the analysis, such as unequal or counter-rotating gas streams or other density ratios. However, it allows us to limit the scope of the study to two main effects, the aerodynamic forcing and the liquid viscosity. With this choice, the results of the LSA are restricted to a two-dimensional parametric space spanned by the global Weber and the Reynolds numbers, $(\We,\Rey)$. The formulation and the numerical tools developed here are nonetheless general, and future studies will explore other options of prescribing the parameters and different parametric combinations. The discussion of the results is structured as follows. The numerical method and the inviscid dispersion relation are first cross-validated in the inviscid limit, $\Rey\to\infty$, in Sec.~\ref{sec:val_cross}. The effect of viscosity on the instability region and on the dispersion curves is examined in Sec.~\ref{sec:res_viscosity}. The structure of the unstable modes across the $(\We,\Rey)$ plane is analyzed in Sec.~\ref{sec:res_mode}.

\subsection{Cross-validation in the inviscid limit}
\label{sec:val_cross}

\begin{figure}[!t]
\centering
\begin{subfigure}[t]
	{3.2in}\includegraphics{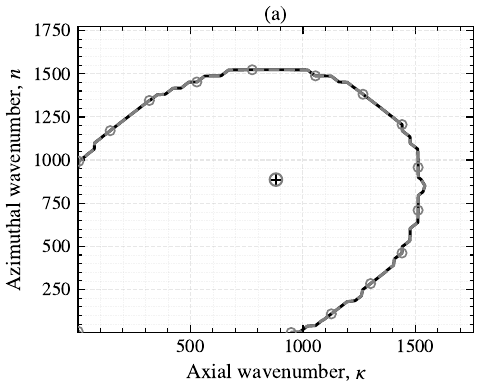}\phantomcaption\label{fig:val_a}
\end{subfigure}\hfill
\begin{subfigure}[t]
	{3.2in}\includegraphics{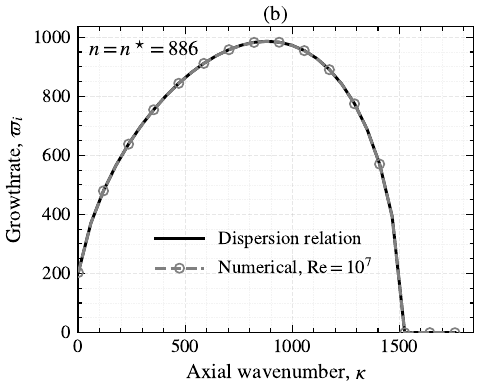}\phantomcaption\label{fig:val_b}
\end{subfigure}
\caption{Cross-validation in the inviscid limit at $\We=10^{3}$: dispersion relation (Sec.~\ref{sec:dispersion}) and numerical solution of the eigenvalue problem at $\Rey=10^{7}$ (Sec.~\ref{sec:formulation}). (a) Neutral curves in the $(\kappa,n)$ plane. Markers indicate the combination of wavenumbers, $(\kappa^\star,n^\star)$, with maximum growthrate $\varpi_i^\star$. (b) Growthrate $\varpi_i(\kappa)$ at $n=n^\star=886$.}
\label{fig:val}
\end{figure}

Firstly, the numerical solution of the eigenvalue problem presented in Sec.~\ref{sec:numerical} is validated against the inviscid dispersion relation, evaluated with the numerical strategy described in Sec.~\ref{sec:dispersion}. The comparison is done at $\We=10^{3}$, with $\Rey=10^{7}$ in the discretized eigenvalue problem so that viscous effects are negligible. Figure~\ref{fig:val_a} presents the neutral curves, $\varpi_i=0$, in the $(\kappa,n)$ plane, and the dominant mode $(\kappa^\star,n^\star)$, which show no appreciable difference between the compared cases. Figure~\ref{fig:val_b} depicts the growthrate along $\kappa$ at the dominant azimuthal mode, $n=n^\star$. The two methods give the same unstable region and the dominant mode, $(\kappa^\star,n^\star)=(880,886)$ with $\varpi_i^\star=986$. Over the unstable region, the growthrates differ by less than $0.25\,\%$ of $\varpi_i^\star$. Therefore, the eigenvalue problem recovers the inviscid dispersion relation as the liquid viscosity vanishes.

Notice that, at this Weber number, the unstable region extends to $\kappa\approx n\approx1500$, and the dominant mode has axial and azimuthal wavenumbers of the order of $\We$ itself. Previous analyses of swirling annular sheets were restricted to gas Weber numbers one to two orders of magnitude lower~\citep{Liao2000AIAA, Liao2001JPP, IbrahimJog2006, Herrero2007, Hui2021}. At wavenumbers of order $10^{3}$, the modified Bessel functions of the dispersion relation cannot be evaluated with standard methods. The evaluation strategy of Sec.~\ref{sec:dispersion} removes this limitation and reveals that, at these Weber numbers, the dominant axial wavenumber and azimuthal mode are comparable to the gas Weber number. 

\subsection{Influence of liquid viscosity}
\label{sec:res_viscosity}

\begin{figure}[p]
\centering
\begin{subfigure}[t]{3.2in}\includegraphics[scale=0.92]{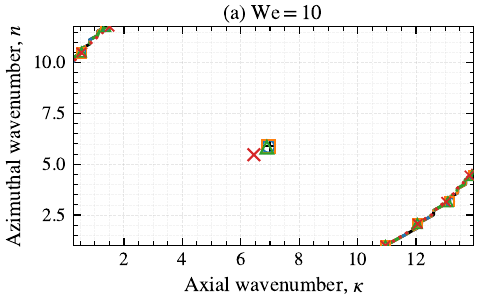}\phantomcaption\label{fig:visc_a}\end{subfigure}\hfill
\begin{subfigure}[t]{3.2in}\includegraphics[scale=0.92]{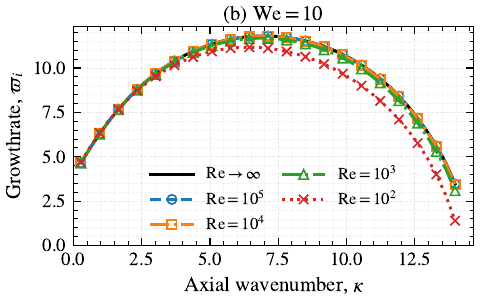}\phantomcaption\label{fig:visc_b}\end{subfigure}\\[2pt]
\begin{subfigure}[t]{3.2in}\includegraphics[scale=0.92]{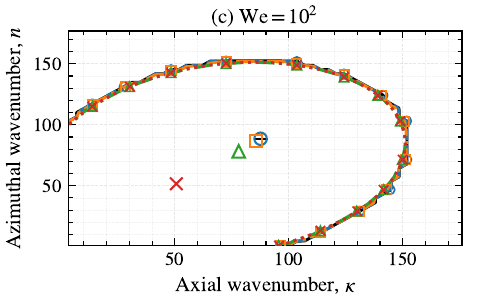}\phantomcaption\label{fig:visc_c}\end{subfigure}\hfill
\begin{subfigure}[t]{3.2in}\includegraphics[scale=0.92]{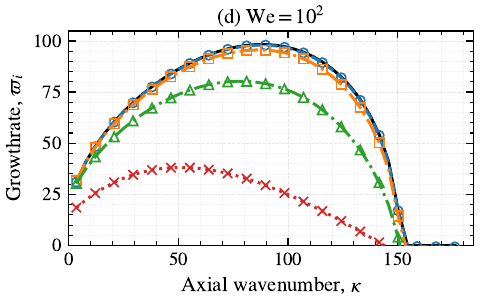}\phantomcaption\label{fig:visc_d}\end{subfigure}\\[2pt]
\begin{subfigure}[t]{3.2in}\includegraphics[scale=0.92]{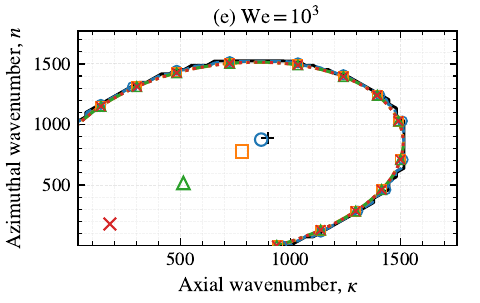}\phantomcaption\label{fig:visc_e}\end{subfigure}\hfill
\begin{subfigure}[t]{3.2in}\includegraphics[scale=0.92]{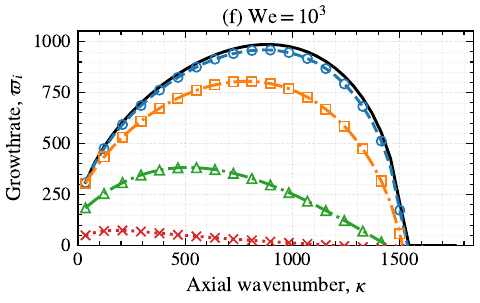}\phantomcaption\label{fig:visc_f}\end{subfigure}\\[2pt]
\begin{subfigure}[t]{3.2in}\includegraphics[scale=0.92]{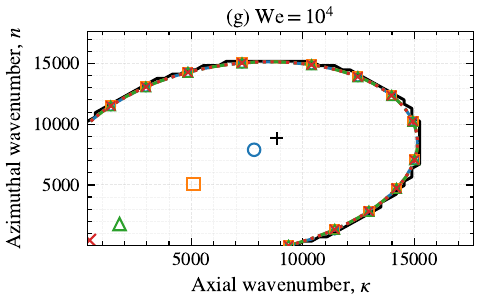}\phantomcaption\label{fig:visc_g}\end{subfigure}\hfill
\begin{subfigure}[t]{3.2in}\includegraphics[scale=0.92]{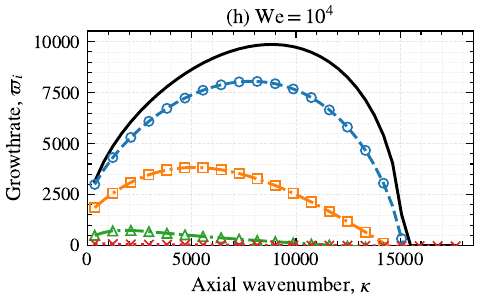}\phantomcaption\label{fig:visc_h}\end{subfigure}
\caption{Influence of the liquid viscosity at $\We=10$, $10^{2}$, $10^{3}$ and $10^{4}$, for $\Rey=10^{2}$--$10^{5}$ and in the inviscid limit, $\Rey\to\infty$. Left: neutral curves, $\varpi_i=0$, in the $(\kappa,n)$ plane. Markers indicate the location of the maximum growthrate, $(\kappa^\star,n^\star)$, for each $\Rey$. Right: growthrate $\varpi_i(\kappa)$ at the most unstable azimuthal wavenumber, $n^\star$, for each $\Rey$.}
\label{fig:visc}
\end{figure}

In this section, we evaluate the impact of viscosity on the stability region and the growthrate at different Weber numbers. Figure~\ref{fig:visc} shows the influence of the Reynolds number at $\We=10$, $10^{2}$, $10^{3}$ and $10^{4}$. The Reynolds number is varied from $\Rey=10^{2}$ to $10^{5}$, and the inviscid limit, $\Rey\to\infty$, is computed using the dispersion relation. The left column shows the neutral curves in the $(\kappa,n)$ plane. Isolated markers indicate the location of the dominant mode with the maximum growthrate at each Reynolds number. The right column shows the growthrate along $\kappa$ at the dominant azimuthal wavenumber $n^\star$ for each Reynolds number.

At every Weber number, the neutral curves of all Reynolds numbers overlap, \textit{i.e.}, viscosity does not change the extent of the unstable region. However, viscous effects reduce the maximum growthrate and shift its location toward lower axial and azimuthal wavenumbers, approximately along the diagonal of the $(\kappa,n)$ plane. Both effects grow with the Weber number. At $\We=10$, the growthrate at $\Rey=10^{2}$ is only $5\,\%$ below the inviscid value (cf.~Fig.~\ref{fig:visc_b}). At $\We=10^{3}$, the maximum growthrate is reduced by $3\,\%$ at $\Rey=10^{5}$, $18\,\%$ at $\Rey=10^{4}$ and $61\,\%$ at $\Rey=10^{3}$ (cf.~Fig.~\ref{fig:visc_f}). At $\We=10^{4}$, the reduction is already $18\,\%$ at $\Rey=10^{5}$ and reaches $61\,\%$ at $\Rey=10^{4}$, with the dominant mode moving from $\kappa^\star\approx8800$ to $5100$ (cf.~Figs.~\ref{fig:visc_g} and~\ref{fig:visc_h}).

These results show that the liquid viscosity influences the growthrate and the dominant scales of the instability but does not affect the extent of the unstable region. A lower growthrate is expected to delay the breakup of the sheet, thereby increasing the breakup length of the primary atomization process. The shift of the dominant mode toward lower wavenumbers favors larger disturbances, which leads to larger initial droplet diameters. Previous studies reported a moderate influence of viscosity~\citep{Liao2001JPP,Hui2021}. The present results show that this influence becomes a first-order effect at the Weber numbers of airblast atomizers, even at Reynolds numbers of $10^{4}$--$10^{5}$. Retaining the influence of viscosity is therefore important to estimate the primary atomization metrics of airblast atomizers in the large Weber number regime.

\begin{figure}[!t]
\centering
\includegraphics[width=\textwidth]{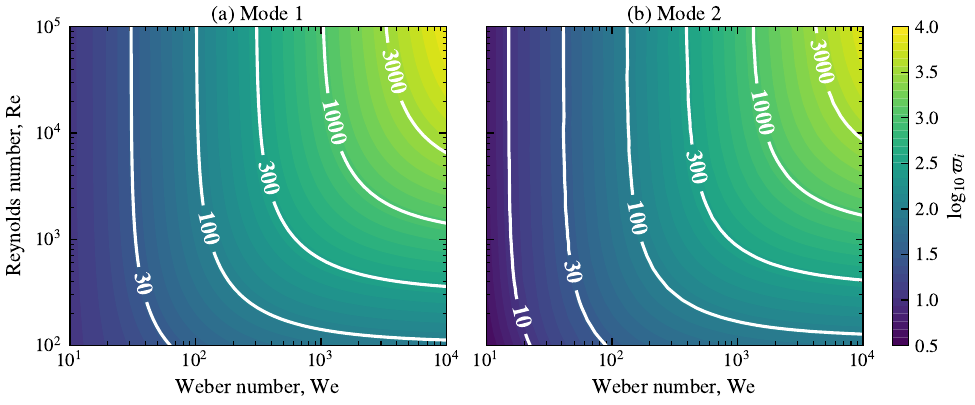}
\caption{Growthrate of the two unstable modes, $\log_{10}\varpi_i$, in the $(\We,\Rey)$ plane. (a) Mode 1, maximized over $(\kappa,n)$. (b) Mode 2, at the wavenumbers $(\kappa^\star,n^\star)$ that maximize the growthrate of mode 1.}
\label{fig:gmax}
\end{figure}

To obtain a global picture of the influence of $\We$ and $\Rey$ on the sheet instability, we now analyze the evolution of the maximum growthrate, $\varpi_i^\star$, over the $(\We,\Rey)$ plane. Varying the Weber number in the range $10\leq\We\leq10^{4}$ and the Reynolds number in the range $10^{2}\leq\Rey\leq10^{5}$, and maximizing the growthrate over $(\kappa,n)$ at each point gives the map of the maximum growthrate, $\varpi_i^\star$, shown in Fig.~\ref{fig:gmax}a.  At high Reynolds number the isolines are vertical: the growthrate depends on the Weber number alone, as in the inviscid limit. As the Reynolds number decreases, the isolines bend and become horizontal, and the growthrate is then controlled by the Reynolds number. At $\We=10^{4}$, the maximum growthrate varies by two orders of magnitude over the range of Reynolds numbers considered, whereas at $\We=10$ it is nearly independent of $\Rey$.

Given that the whole eigenvalue spectrum is available at each $(\kappa,n)$, the second most unstable mode is obtained together with the dominant one. In what follows, we refer to the first and second most unstable modes by mode 1 and mode 2, respectively. The growthrate of mode 2, evaluated at $(\kappa^\star,n^\star)$, is shown in Fig.~\ref{fig:gmax}b. By definition, the growthrate of mode 2 is always lower than that of mode 1 over the whole $(\We, \Rey)$ plane. Its isolines have the same shape: vertical at high Reynolds numbers and horizontal at low ones. The two modes, however, approach each other as the Weber number increases. At $\We=10$, the growthrate of mode 2 is $30$--$50\,\%$ of that of mode 1, whereas for $\We\geq10^{2}$ it is $76$--$88\,\%$ of it. At large Weber numbers, therefore, the instability is not carried by a single mode, and two disturbances grow at comparable rates. The nature of these two modes is analyzed in Sec.~\ref{sec:res_mode}.

\subsection{Mode structure and interface decoupling}
\label{sec:res_mode}

The objective of this section is to analyze the structure of the unstable modes across the $(\We,\Rey)$ plane. As illustrated in Fig.~\ref{fig:sample_sol}, the  eigenvalue problem yields, for each $(\kappa,n)$, the whole eigenvalue spectrum together with the eigenfunctions. This procedure ensures that the sinuous and the varicose modes are obtained simultaneously. In the literature, the sinuous mode is usually reported as the dominant one. Here, both modes are followed across the whole $(\We,\Rey)$ plane. This analysis is performed with the aid of the energy budget of the perturbation eigenfunctions, which decomposes the growthrate of a mode into the contributions of the individual physical mechanisms~\citep{Lin2003, Hui2021}. 

In dimensionless variables, the kinetic energy of the disturbance contained in the sheet over one axial wavelength, $\lambda = 2\pi/\kappa$, is,
\begin{equation}
E = \frac{1}{2}\int_{\mathcal{V}} \left|\mathbf{u}'\right|^{2}  \mathrm{d}V,   \qquad     \mathcal{V} = \left\{ h\le \eta \le 1,\; 0\le\theta\le2\pi,\;     0\le x\le\lambda \right\}.
\label{eq:app_energy}
\end{equation}
Since the disturbance is complex, its energy density is $|\mathbf{u}'|^{2} = \mathbf{u}'\cdot\mathbf{u}'^{*}$. For a normal mode, the exponential factors combine as $e^{-\mathrm{i}\varpi t}\,e^{\mathrm{i}\varpi^{*}t} = e^{2\varpi_{i}t}$ and the dependence on $x$ and $\theta$ cancels, so that $|\mathbf{u}'|^{2} = |\hat{\mathbf{u}}|^{2}e^{2\varpi_{i}t}$. Hence $E(t) = E_{0}\,e^{2\varpi_{i}t}$ and,
\begin{equation}
\varpi_{i} = \frac{1}{2E}\,\frac{\mathrm{d}E}{\mathrm{d}t},
\label{eq:app_wi_energy}
\end{equation}
which identifies the growthrate with the rate of change of the disturbance energy: the mode is unstable when the disturbance gains energy. In normal-mode form the momentum equations of the sheet can be written as,
\begin{equation}
\varpi\,\hat{\mathbf{u}} = \hat{\mathbf{F}}_{\mathrm{conv}} + \hat{\mathbf{F}}_{\mathrm{press}} + \hat{\mathbf{F}}_{\mathrm{diff}},
\label{eq:app_modal}
\end{equation}
where $\hat{\mathbf{F}}_{\mathrm{conv}}$ collects the terms involving the base flow, $\hat{\mathbf{F}}_{\mathrm{press}} = -\mathrm{i}\,\hat\nabla\hat p$, with $\hat\nabla = (\mathrm{i}\kappa,\,\mathrm{d}/\mathrm{d}\eta,\, \mathrm{i}n/\eta)$ the modal gradient, and $\hat{\mathbf{F}}_{\mathrm{diff}}$ the viscous diffusion terms. The factor arising from the temporal derivative in the normal-mode formulation is absorbed into the definition of the forcing terms, such that the equations are written directly in terms of $\varpi\,\hat{\mathbf{u}}$. Taking the inner product of Eq.~\eqref{eq:app_modal} with $\hat{\mathbf{u}}^{*}$ and integrating over the sheet gives,
\begin{equation}
\varpi\,\hat{E}_{2} = \sum_{j}\int_{h}^{1}\hat{\mathbf{u}}^{*}\cdot\hat{\mathbf{F}}_{j}\, \eta\,\mathrm{d}\eta, \qquad\text{with}\qquad \hat{E}_{2} = \int_{h}^{1}\left|\hat{\mathbf{u}}\right|^{2} \eta\,\mathrm{d}\eta.
\label{eq:app_projection}
\end{equation}
Here, the index $j$ iterates over the three mechanisms that contribute to the instability: the convective, pressure and viscous terms from Eq.~\eqref{eq:app_modal}. Since $\hat{E}_{2}$ is real and positive, the imaginary part of Eq.~\eqref{eq:app_projection} yields,
\begin{equation}
\varpi_{i,j} = \frac{\mathbb{I}\mathrm{m}\left[\displaystyle\int_{h}^{1} \hat{\mathbf{u}}^{*}\cdot\hat{\mathbf{F}}_{j}\,\eta\,\mathrm{d}\eta\right]} {\hat{E}_{2}}.
\label{eq:app_wi_j}
\end{equation}
Each contribution, $\varpi_{i,j}$, measures the rate at which mechanism $j$ supplies or removes energy to the system. A positive contribution, $\varpi_{i,j}>0$, supplies energy to the disturbance and is destabilizing while a negative one, $\varpi_{i,j}<0$, removes energy and is stabilizing. The sum of all the contributions is equal to the net growthrate of the mode,
\begin{equation}
\varpi_{i} = \sum_{j}\varpi_{i,j}.
\end{equation}

Using the complex conjugate of the continuity equation, Eq.~\eqref{eq:cont_3stream}, the pressure term can be written as a divergence, $\hat{\mathbf{u}}^{*}\cdot\hat\nabla\hat p = \eta^{-1}\,\mathrm{d}(\eta\,\hat p\,\hat v^{*})/\mathrm{d}\eta$, and Gauss's theorem reduces its volume integral to one over the boundary of $\mathcal{V}$. The contributions of the faces $x=0,\lambda$ and $\theta = 0,2\pi$ cancel by periodicity, and only the two interfaces remain, where the outward normals are $+\mathbf{e}_{\eta}$ at $\eta=1$ and $-\mathbf{e}_{\eta}$ at $\eta=h$. In radial form:
\begin{equation}
\int_{h}^{1}\hat{\mathbf{u}}^{*}\cdot\hat\nabla\hat p\; \eta\,\mathrm{d}\eta  = \Big[\,\eta\,\hat p_{l}\,\hat v_{l}^{*}\,\Big]_{h}^{1},
\label{eq:app_gauss}
\end{equation}
and, since $\mathbb{I}\mathrm{m}(-\mathrm{i}A) = -\mathbb{R}\mathrm{e}(A)$,
\begin{equation}
\varpi_{i,\mathrm{press}} = -\frac{1}{\hat{E}_{2}}\,\mathbb{R}\mathrm{e}\!\left[  \hat p_{l}(1)\,\hat v_{l}^{*}(1)  - h\,\hat p_{l}(h)\,\hat v_{l}^{*}(h)\right].
\label{eq:app_press}
\end{equation}
The liquid pressure at each interface is eliminated by means of the normal-stress balance of Sec.~\ref{sec:disturbance_eqs}, which expresses it as the sum of the gas pressure, the viscous normal stress, the centrifugal terms of the two adjacent phases and the capillary term:
\begin{align}
\hat p_{l}(1) &= \hat p_{o}(1) + \frac{2}{\mathrm{Re}}\,\hat v_{l}'(1) + \frac{4\,\mathrm{i}\,n\,S_{l}}{\mathrm{Re}}\,\hat\eta_{b} + \left[-S_{l}^{2} + g_{o}S_{o}^{2} - \frac{1-n^{2}-\kappa^{2}}{\mathrm{We}_{l}}\right]\hat\eta_{b},
\label{eq:app_pl_outer}\\
\hat p_{l}(h) &= \hat p_{i}(h) + \frac{2}{\mathrm{Re}}\,\hat v_{l}'(h) + \frac{4\,\mathrm{i}\,n\,S_{l}}{\mathrm{Re}\,h^{3}}\,\hat\eta_{a} + \left[g_{i}\,h\,S_{i}^{2} - \frac{S_{l}^{2}}{h^{3}} + \frac{1}{\mathrm{We}_{l}}\left(\frac{1-n^{2}}{h^{2}}-\kappa^{2}\right) \right]\hat\eta_{a}.
\label{eq:app_pl_inner}
\end{align}
Substituting Eqs.~\eqref{eq:app_pl_outer}--\eqref{eq:app_pl_inner} into Eq.~\eqref{eq:app_press} splits the pressure work into ten contributions, all of the same form:
\begin{equation}
\varpi_{i,j} = \frac{\epsilon_{m}\,\eta_{m}}{\hat{E}_{2}}\, \mathbb{R}\mathrm{e}\!\left[\mathcal{X}_{j}\, \hat v_{l}^{*}(\eta_{m})\right], \qquad (\epsilon_{b},\eta_{b}) = (-1,\,1),  \quad   (\epsilon_{a},\eta_{a}) = (+1,\,h),
\label{eq:app_interfacial}
\end{equation}
where $\mathcal{X}_{j}$ is the corresponding term of $\hat p_{l}(\eta_{m})$, as listed in Table~\ref{tab:budget_terms}.  The growthrate is thus expressed as the sum of the two volume contributions and the ten interfacial ones:
\begin{equation}
\varpi_{i} = \varpi_{i,\mathrm{conv}} + \varpi_{i,\mathrm{diff}}  + \sum_{j\,\in\,\text{outer}}\varpi_{i,j} + \sum_{j\,\in\,\text{inner}}\varpi_{i,j}.
\label{eq:app_total}
\end{equation}

Using the sinuous mode of the stability analysis from Fig.~\ref{fig:sample_sol} as an example ($\We=10$, $\Rey=10^4$, $g_i=g_o=10^{-3}$, $s_i=s_o=1$ and $h=0.9$), the contribution of the interfacial terms at the outer interface is the following. The gas pressure disturbance (PRGO) is the main destabilizing mechanism and represents $128\,\%$ of the growthrate. Surface tension (SUTO) is the main stabilizing mechanism: it opposes the corrugation of the interface, with a negative contribution equal to $64\,\%$ of the growthrate. The centrifugal terms are one order of magnitude smaller: the liquid swirl (LSSO) is destabilizing and the gas swirl (OGS) is stabilizing, with contributions of $+8\,\%$ and $-8\,\%$. The viscous normal stress (SHNO) is negligible ($<0.1\,\%$) at these Weber and Reynolds numbers. The contributions at the inner interface are qualitatively similar, except that the centrifugal terms have the opposite sign.

\begin{table}[!htbp]
\centering
\caption{Interfacial contributions to the energy budget. Each is evaluated from Eq.~\eqref{eq:app_interfacial} with the term  $\mathcal{X}_{j}$ of the liquid pressure at the corresponding interface.}
\label{tab:budget_terms}
\begin{tabular}{l c l l}
    \toprule
    Term & Interface & $\mathcal{X}_{j}$ & Mechanism \\
    \midrule
    PRGO & $\eta=1$ & $\hat p_{o}$
         & outer-gas pressure disturbance \\
    SUTO & $\eta=1$ & $-\left(1-n^{2}-\kappa^{2}\right)\hat\eta_{b}/\mathrm{We}_{l}$
         & surface tension \\
    LSSO & $\eta=1$ & $-S_{l}^{2}\,\hat\eta_{b}$
         & centrifugal force, liquid swirl \\
    OGS  & $\eta=1$ & $g_{o}S_{o}^{2}\,\hat\eta_{b}$
         & centrifugal force, outer-gas swirl \\
    SHNO & $\eta=1$ & $\left(2\hat v_{l}'+4\mathrm{i}nS_{l}\hat\eta_{b}\right)/\mathrm{Re}$
         & viscous normal stress \\
    \midrule
    PRGI & $\eta=h$ & $\hat p_{i}$
         & inner-gas pressure disturbance \\
    SUTI & $\eta=h$ & $\left[(1-n^{2})/h^{2}-\kappa^{2}\right]\hat\eta_{a}/\mathrm{We}_{l}$
         & surface tension \\
    LSSI & $\eta=h$ & $-S_{l}^{2}\,\hat\eta_{a}/h^{3}$
         & centrifugal force, liquid swirl \\
    IGS  & $\eta=h$ & $g_{i}\,h\,S_{i}^{2}\,\hat\eta_{a}$
         & centrifugal force, inner-gas swirl \\
    SHNI & $\eta=h$ & $\left(2\hat v_{l}'+4\mathrm{i}nS_{l}\hat\eta_{a}/h^{3}\right)/\mathrm{Re}$
         & viscous normal stress \\
    \bottomrule
\end{tabular}
\end{table}

\begin{figure}[p]
\centering
\includegraphics[width=0.92\textwidth]{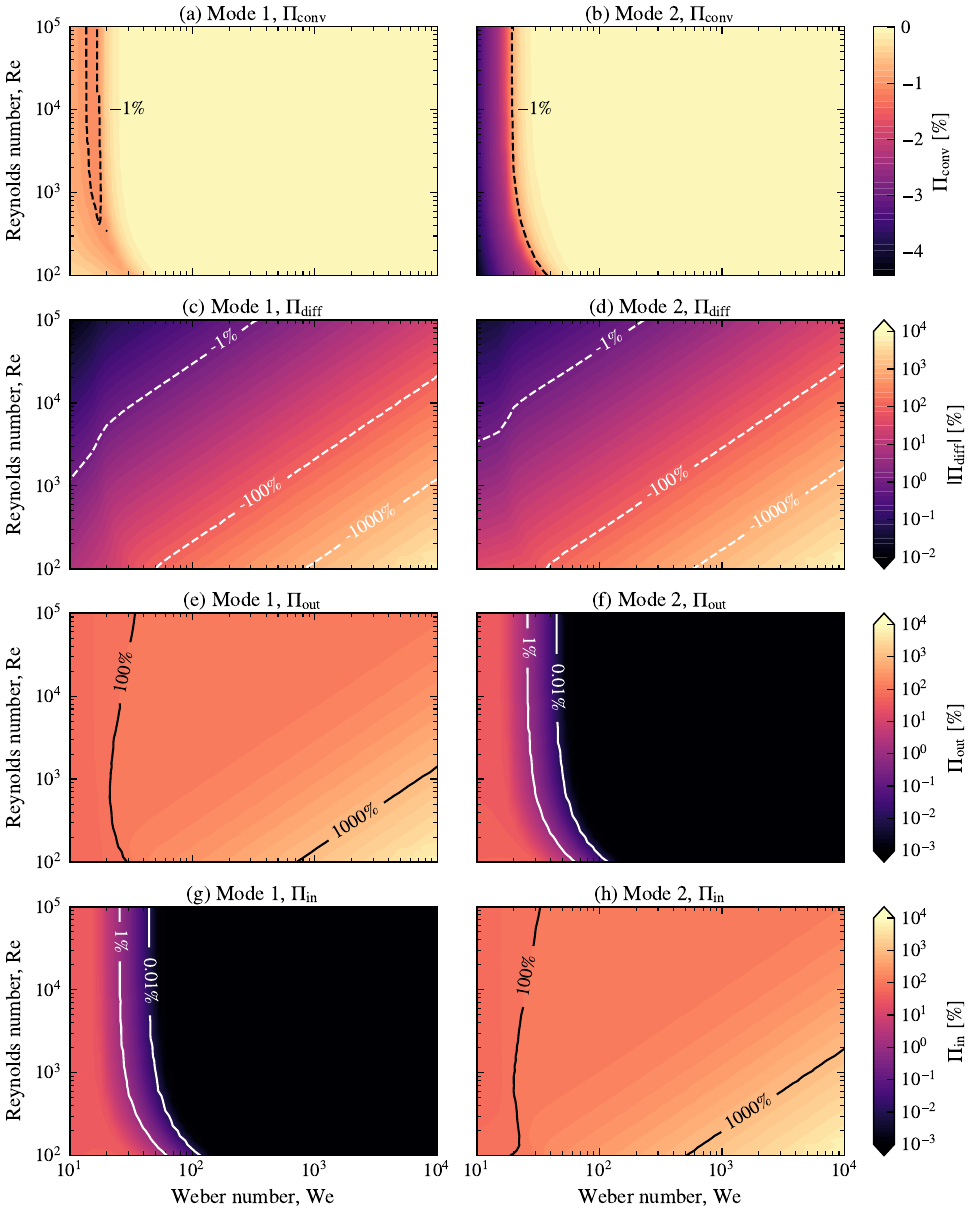}
\caption{Energy budget of mode 1 (left) and mode 2 (right) in the $(\We,\Rey)$ plane. The different terms are expressed as a percentage of the growthrate of each mode (cf.~Eq.~\eqref{eq:Pi}). (a, b) Convection, $\Pi_{\rm conv}$. (c, d) Viscous diffusion, $\Pi_{\rm diff}$. (e, f) Outer interface forcing, $\Pi_{\rm out}$. (g, h) Inner interface forcing, $\Pi_{\rm in}$. Linear color scale in (a, b) and logarithmic in (c)--(h). Dashed isolines denote negative values.}
\label{fig:budget}
\end{figure}

For every $(\We,\Rey)$ of the map of Fig.~\ref{fig:gmax}, the combination of wavenumbers $(\kappa^\star,n^\star)$ that maximizes the growthrate of mode 1 is computed. The energy budget of Eq.~\eqref{eq:app_total} is then evaluated for the two unstable modes at that point. The interfacial terms of Table~\ref{tab:budget_terms} are aggregated at each interface, and the four contributions of Eq.~\eqref{eq:app_total} are expressed as a percentage of the growthrate of the mode,
\begin{equation}
\Pi_{\rm conv}=\frac{100}{\varpi_i}\varpi_{i,\rm conv}, \qquad \Pi_{\rm diff}=\frac{100}{\varpi_i}\varpi_{i,\rm diff}, \qquad \Pi_{\rm out}=\frac{100}{\varpi_i}\sum_{j\,\in\,\text{outer}}\varpi_{i,j}, \qquad \Pi_{\rm in}=\frac{100}{\varpi_i}\sum_{j\,\in\,\text{inner}}\varpi_{i,j},
\label{eq:Pi}
\end{equation}
so that $\Pi_{\rm conv}+\Pi_{\rm diff}+\Pi_{\rm out}+\Pi_{\rm in}=100$. These four contributions are shown in Fig.~\ref{fig:budget} for the two most unstable modes.

The volume terms, \textit{i.e.} the convective and diffusion contributions, are shown in Figs.~\ref{fig:budget}a--d. The convection term has a negative (stabilizing) contribution to the growthrate but it is small everywhere: it contributes to less than 5\% of the growthrate value at low Weber numbers. The diffusion term is also negative and therefore stabilizing. Because its magnitude varies by several orders of magnitude across the $(\We, \Rey)$ plane, Figs.~\ref{fig:budget}c--d show its absolute value in logarithmic scale. The magnitude of $\Pi_{\rm diff}$ increases with the Weber number and decreases with the Reynolds number. It is below $1\,\%$ at $\We\simeq10$ and $\Rey\simeq10^{4}$, about $25\,\%$ at $\We\simeq10^{3}$ and $\Rey\simeq10^{4}$, and exceeds $1000\,\%$ at $\We\simeq10^{4}$ and $\Rey\simeq10^{3}$. The two modes behave in the same way, with a slightly larger viscous dissipation in mode 2. These results show that viscous dissipation is a dominant mechanism at high Weber and moderate Reynolds numbers, with a total contribution that exceeds many times the growthrate itself. The instability is mainly controlled by the competition between the viscous dissipation and the aerodynamic forcing, represented by the contribution of the inner and outer interface terms. 

The interfacial terms are shown in Figs.~\ref{fig:budget}e--h. At low Weber numbers, both interfaces contribute to both modes. At $\We=10$ and $\Rey\approx10^{4}$, the outer and inner interfaces supply $64\,\%$ and $37\,\%$ of the growthrate of mode 1, the sinuous mode, and $40\,\%$ and $64\,\%$ of that of mode 2, the varicose mode. The two interfaces are coupled through the pressure and velocity perturbations across the liquid sheet, and the two modes are the in-phase and out-of-phase combinations of their deformations as shown in Fig.~\ref{fig:sample_sol}. When the Weber number increases, the contribution of the inner interface to mode 1 and that of the outer interface to mode 2 vanish (cf.~Figs.~\ref{fig:budget}f and~\ref{fig:budget}g). Both decay by several orders of magnitude over a narrow range of $\We$, and fall below $0.01\,\%$ at $\We\approx50$ for $\Rey\gtrsim2\times10^{3}$, and at $\We\approx10^{2}$ for $\Rey=10^{2}$. Above this range, the energy of mode 1 is supplied only by the outer interface and that of mode 2 only by the inner interface (cf.~Figs.~\ref{fig:budget}e and~\ref{fig:budget}h). In both cases this contribution is many times higher than the growthrate itself, reaching about $7000\,\%$ and $9000\,\%$ at $\We=10^{4}$ and $\Rey=10^{2}$. In this case, the dominant mode has become a disturbance of the outer interface and the second mode a disturbance of the inner interface. 

\begin{figure}[!t]
\centering
\includegraphics[width=0.9\textwidth]{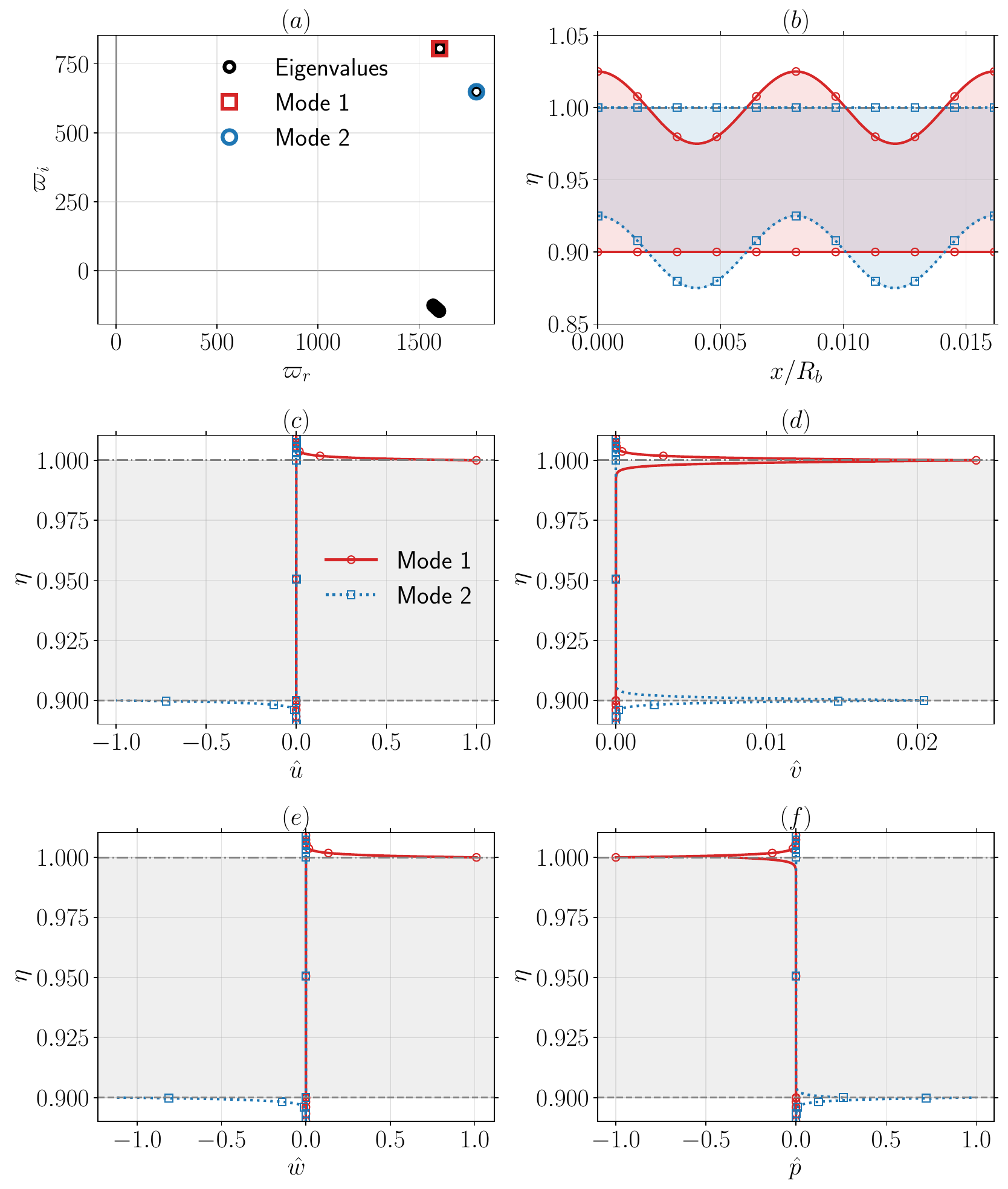}
\caption{Dominant mode at $\We=10^{3}$ and $\Rey=10^{4}$, $(\kappa^\star,n^\star)=(778,\,786)$. (a) Eigenvalue spectrum; mode 1 and mode 2 are highlighted with a red square and a blue circle, respectively. (b) Sheet corrugation of the two modes. (c)--(f) Radial variation of the velocity and pressure perturbations across the three flow regions. The shaded region represents the non-perturbed liquid sheet.}
\label{fig:modes_hi}
\end{figure}

To illustrate this interface decoupling, the structure of the decoupled modes is shown in Fig.~\ref{fig:modes_hi} for $\We=10^{3}$ and $\Rey=10^{4}$. It can be compared with Fig.~\ref{fig:sample_sol}, at $\We=10$. Mode 1, with $\varpi=1603+805\,\mathrm{i}$, deforms only the outer interface: the inner displacement, $\hat{\eta}_a$, and the perturbations in the inner gas are zero. Mode 2, with $\varpi=1784+649\,\mathrm{i}$, is a corrugation of the inner interface alone, $\hat{\eta}_a$, and leaves the outer interface and the outer gas undisturbed. In both modes the perturbation fields are confined to a thin layer at the deformed interface, which is consistent with dominant wavenumbers of the order of $\We$. 

These results show that the structure of the dominant modes changes with the Weber number. At low $\We$, both interfaces deform and we observe the well-documented sinuous and varicose modes. As $\We$ increases, the two interfaces decouple and each unstable mode corresponds to the deformation of a single interface. In this case, the mode growthrate is set by the balance between the aerodynamic forcing at that interface and viscous dissipation. Which interface carries the dominant mode depends on how the dimensionless parameters are fixed. In the present study, the outer interface mode dominates. Nonetheless, if the inner gas Weber number exceeded that of the outer gas, for instance, the inner interface mode could become dominant.

\section{Conclusions}
\label{sec:conclusions}

In this work, we have developed a linear stability analysis of a swirling viscous annular liquid sheet surrounded by two swirling gas streams. The linearized equations are discretized across the three flow regions, treating the interface displacements as part of the solution. This formulation leads to a generalized eigenvalue problem that provides the full eigenvalue spectrum and the deformation modes. We have analyzed the stability over Weber numbers from $10$ to $10^{4}$ and Reynolds numbers from $10^{2}$ to the inviscid limit.

To validate the numerical method in the inviscid limit, we have compared its results against the closed-form dispersion relation derived by~\citet{IbrahimJog2006, Bassam}. At high Weber numbers, the most unstable disturbances reach axial and azimuthal wavenumbers of order $10^{3}$--$10^{4}$, where the modified Bessel function terms of the dispersion relation cannot be evaluated with standard methods. To overcome this limitation, we have developed a bounded evaluation strategy that combines the exponentially scaled Bessel functions at moderate orders with uniform asymptotic expansions of Debye at large orders.

The results have shown that the liquid viscosity does not change the extent of the unstable region in the $(\kappa,n)$ plane. However, viscous effects reduce the maximum growthrate and shift the dominant mode $(\kappa^{\star},n^{\star})$ toward lower wavenumbers. This effect becomes more pronounced as the Weber number increases. While the growthrate reduction is only about $5\,\%$ at $\We=10$ and $\Rey=10^{2}$, it reaches $61\,\%$ at $\We=10^{4}$ and $\Rey=10^{4}$. Lower growthrates and smaller dominant wavenumbers indicate longer breakup lengths and larger initial droplet sizes in the high-$\We$ regime.

Two unstable modes govern the sheet deformation across the entire $(\We,\Rey)$ plane. By means of an energy budget of the eigenfunctions, we have analyzed how the structure of these modes changes with $\We$. At low Weber numbers, it has been found that both interfaces are coupled and contribute to both modes, which correspond to the classical sinuous and varicose modes. Above $\We\approx50$--$100$, the two interface deformations are decoupled. In this regime, one unstable mode is driven solely by the outer interface and the other is driven solely by the inner interface.

In the present study, we have fixed the geometry, density ratios, rotation directions, and momentum-flux ratios to isolate the effects of aerodynamic forcing and liquid viscosity. Future work will explore other combinations of dimensionless parameters, such as unequal gas streams, counter-rotating configurations, and different density ratios.

\appendix

\section{Matrices of the generalized eigenvalue problem} \label{app:matrices}
In this appendix, we provide the explicit expressions for the left and right-hand side matrices of the generalized eigenvalue problem from Sec.~\ref{sec:numerical}.  The matrices $\boldsymbol{L}$ and $\boldsymbol{R}$ in Eq.~\eqref{eq:matrix_gevp_nd_swirl_liq} are block diagonal before the boundary and interface conditions are imposed, with one block per flow region ordered as in the state vector $ \boldsymbol{\hat{\phi}}$, (cf.~Eq.~\eqref{eq:state_vector}),
\begin{equation}
\boldsymbol{L} = \mathrm{diag}\left(\boldsymbol{L}_o,\, \boldsymbol{L}_l,\, \boldsymbol{L}_i\right), \qquad \boldsymbol{R} = \mathrm{diag}\left(\boldsymbol{R}_o,\, \boldsymbol{R}_l,\, \boldsymbol{R}_i\right).
\label{eq:LR_blocks}
\end{equation}
The sizes of the outer gas, liquid and inner gas blocks are $4N_o+1$, $4N_l$ and $4N_i+1$, respectively. The blocks of $\boldsymbol{L}$ are,
\begin{equation}
\boldsymbol{L}_o = \boldsymbol{L}_i = \mathrm{diag}\left(\boldsymbol{I},\, \boldsymbol{I},\, \boldsymbol{I},\, \boldsymbol{0},\, 1\right), \qquad \boldsymbol{L}_l = \mathrm{diag}\left(\boldsymbol{I},\, \boldsymbol{I},\, \boldsymbol{I},\, \boldsymbol{0}\right),
\label{eq:L_blocks}
\end{equation}
where the zero block corresponds to the continuity equation and the scalar to the interface displacement, $\hat\eta_b$ or $\hat\eta_a$. The blocks of $\boldsymbol{R}$ are,
\begin{equation}
\setlength{\arraycolsep}{3pt}
\boldsymbol{R}_o =
\begin{bmatrix}
    \boldsymbol{A}_o & \boldsymbol{0} & \boldsymbol{0} & \dfrac{\kappa}{g_o}\boldsymbol{I} & \boldsymbol{0} \\[4mm]
    \boldsymbol{0} & \boldsymbol{A}_o & \mathrm{i}\,\boldsymbol{C}_o & -\dfrac{\mathrm{i}}{g_o}\boldsymbol{D}_o & \boldsymbol{0} \\[4mm]
    \boldsymbol{0} & \boldsymbol{0} & \boldsymbol{A}_o & \dfrac{n}{g_o}\boldsymbol{\eta}_o^{-1} & \boldsymbol{0} \\[4mm]
    \mathrm{i}\kappa\,\boldsymbol{I} & \boldsymbol{\eta}_o^{-1} + \boldsymbol{D}_o & \mathrm{i}n\,\boldsymbol{\eta}_o^{-1} & \boldsymbol{0} & \boldsymbol{0} \\[4mm]
    \boldsymbol{0}^{T} & \mathrm{i}\,\boldsymbol{e}_{1}^{T} & \boldsymbol{0}^{T} & \boldsymbol{0}^{T} & a_o
\end{bmatrix},
\qquad \boldsymbol{R}_i =
\begin{bmatrix}
    \boldsymbol{A}_i & \boldsymbol{0} & \boldsymbol{0} & \dfrac{\kappa}{g_i}\boldsymbol{I} & \boldsymbol{0} \\[4mm]
    \boldsymbol{0} & \boldsymbol{A}_i & \mathrm{i}\,\boldsymbol{C}_i & -\dfrac{\mathrm{i}}{g_i}\boldsymbol{D}_i & \boldsymbol{0} \\[4mm]
    \boldsymbol{0} & -\mathrm{i}\,\boldsymbol{C}_i & \boldsymbol{A}_i & \dfrac{n}{g_i}\boldsymbol{\eta}_i^{-1} & \boldsymbol{0} \\[4mm]
    \mathrm{i}\kappa\,\boldsymbol{I} & \boldsymbol{\eta}_i^{-1} + \boldsymbol{D}_i & \mathrm{i}n\,\boldsymbol{\eta}_i^{-1} & \boldsymbol{0} & \boldsymbol{0} \\[4mm]
    \boldsymbol{0}^{T} & \mathrm{i}\,\boldsymbol{e}_{N_i}^{T} & \boldsymbol{0}^{T} & \boldsymbol{0}^{T} & a_i
\end{bmatrix},
\label{eq:R_gas}
\end{equation}
\begin{equation}
\boldsymbol{R}_l =
\begin{bmatrix}
    \boldsymbol{A}_l + \dfrac{\mathrm{i}}{\Rey}\boldsymbol{\Delta}_0 & \boldsymbol{0} & \boldsymbol{0} & \kappa\,\boldsymbol{I} \\[4mm]
    \boldsymbol{0} & \boldsymbol{A}_l + \dfrac{\mathrm{i}}{\Rey}\boldsymbol{\Delta}_1 & \mathrm{i}\,\boldsymbol{C}_l + \dfrac{2n}{\Rey}\boldsymbol{\eta}_l^{-2} & -\mathrm{i}\,\boldsymbol{D}_l \\[4mm]
    \boldsymbol{0} & -\dfrac{2n}{\Rey}\boldsymbol{\eta}_l^{-2} & \boldsymbol{A}_l + \dfrac{\mathrm{i}}{\Rey}\boldsymbol{\Delta}_1 & n\,\boldsymbol{\eta}_l^{-1} \\[4mm]
    \mathrm{i}\kappa\,\boldsymbol{I} & \boldsymbol{\eta}_l^{-1} + \boldsymbol{D}_l & \mathrm{i}n\,\boldsymbol{\eta}_l^{-1} & \boldsymbol{0}
\end{bmatrix}.
\label{eq:R_liquid}
\end{equation}
In these expressions, $\boldsymbol{I}$ and $\boldsymbol{0}$ are the identity and zero matrices with the size required in each block, $\boldsymbol{D}_j$ and $\boldsymbol{D}_j^{2}$ are the first and second order differentiation matrices of the grid region $j$, $\boldsymbol{\eta}_j=\mathrm{diag}(\eta_{j,\,q})$ is the diagonal matrix of radial coordinates, and $\boldsymbol{e}_{1}$ and $\boldsymbol{e}_{N_i}$ are the unit vectors that select the grid point located at the interface, namely the first point of the outer gas ($\eta=1$) and the last point of the inner gas ($\eta=h$). The base-flow and viscous operators are
\begin{equation}
\boldsymbol{A}_j = \kappa\sqrt{\frac{\mathrm{We}_j}{g_j\,\Wel}}\,\boldsymbol{I} + n\,s_j\,\boldsymbol{\eta}_j^{-1}\,\bar{\boldsymbol{w}}_j, \qquad \boldsymbol{C}_j = 2\,s_j\,\boldsymbol{\eta}_j^{-1}\,\bar{\boldsymbol{w}}_j, \qquad \boldsymbol{\Delta}_m = \boldsymbol{D}_l^{2} + \boldsymbol{\eta}_l^{-1}\boldsymbol{D}_l - \left[\kappa^{2}\boldsymbol{I} + \left(n^{2}+m\right)\boldsymbol{\eta}_l^{-2}\right],
\label{eq:ACD_def}
\end{equation}
with $\bar{\boldsymbol{w}}_j=\mathrm{diag}\left(|\bar w_j|\right)$, so that $\boldsymbol{\eta}_i^{-1}\bar{\boldsymbol{w}}_i=S_i\boldsymbol{I}$, $\boldsymbol{\eta}_l^{-1}\bar{\boldsymbol{w}}_l=S_l\boldsymbol{\eta}_l^{-2}$ and $\boldsymbol{\eta}_o^{-1}\bar{\boldsymbol{w}}_o=S_o\boldsymbol{\eta}_o^{-2}$, and $g_l=s_l=1$. The scalars in the last row of $\boldsymbol{R}_o$ and $\boldsymbol{R}_i$ express the gas-side kinematic relation at each interface and read,
\begin{equation}
a_o = \kappa\sqrt{\frac{\Weo}{g_o\,\Wel}} + n\,s_o\,S_o, \qquad a_i = \kappa\sqrt{\frac{\Wei}{g_i\,\Wel}} + n\,s_i\,S_i.
\label{eq:a_scalars}
\end{equation}

\section{Dispersion relation coefficients}\label{app:coeffs}
This appendix lists the coefficients of the dispersion relation, Eq.~\eqref{eq:dispersion}, for the inviscid problem from~\citet{Bassam, IbrahimJog2006}.
\begin{equation}
\label{eq:coeff-1}
c_1=-B_n+g_oG_n
\end{equation}
\begin{equation}
c_2= -2\left(ns_l\sqrt{\frac{\Wesl{}}{\Wel{}}}+\kappa \right)B_n + 2g_o \left(ns_o\sqrt{\frac{\Weso{}}{g_o\Wel{}}}+\kappa\sqrt{\frac{\Weo{}}{g_o\Wel{}}} \right)G_n
\end{equation}
\begin{equation}
\begin{aligned}
c_3 &= \frac{\kappa}{\Wel{}} \left[ (1-n^2-\kappa^2)+\Wesl{}-\Weso{} \right] + \left( ns_l\sqrt{\frac{\Wesl{}}{\Wel{}}}+\kappa \right)^2B_n  - \left( ns_o\sqrt{\frac{\Weso{}}{\Wel{}}}+\kappa\sqrt{\frac{\Weo{}}{\Wel{}}} \right)^2G_n
\end{aligned}
\end{equation}
\begin{equation}
c_4= \left( ns_i\sqrt{\frac{\Wesi{}}{g_i\Wel{}}} +\kappa\sqrt{\frac{\Wei{}}{g_i\Wel{}}} \right)
\end{equation}
\begin{equation}
c_5= \frac{4\Wesi{}}{g_i\Wel{}}
\end{equation}
\begin{equation}
c_6= \frac{\kappa}{h^2\Wel{}} \left( 1-n^2-(h\kappa)^2 \right)  + h\kappa\frac{\Wesi{}}{\Wel{}} - \frac{\kappa}{h^3}\frac{\Wesl{}}{\Wel{}}
\end{equation}
\begin{equation}
c_7= c_1C_n-Q_nS_n
\end{equation}
\begin{equation}
c_8= -c_2C_n-c_1C_nb_3+2b_1Q_nS_n
\end{equation}
\begin{equation}
c_9= -c_3C_n + c_2C_nb_3 + c_1C_nb_4 - 2Q_nS_nb_2 -Q_nS_nb_1^2+ c_1c_6
\end{equation}
\begin{equation}
c_{10}= c_3C_nb_3 - c_2C_nb_4 + 2Q_nS_nb_1b_2 - c_2c_6
\end{equation}
\begin{equation}
c_{11} = -( c_3C_nb_4 + Q_nS_nb_2^2 + c_3c_6)
\end{equation}
\begin{equation}
c_{12} = c_2+2c_1c_4
\end{equation}
\begin{equation}
c_{13} = c_3 - 2c_2c_4 - c_1c_4^2 + c_1c_5
\end{equation}
\begin{equation}
c_{14} = -2c_3c_4 + c_2c_4^2 - c_2c_5
\end{equation}
\begin{equation} 
c_{15} = c_3c_4^2 - c_3c_5
\end{equation}
\begin{equation}
\label{eq:coeff-16}
c_{16} = \frac{2n}{h\kappa}s_i \sqrt{\frac{\Wesi{}}{g_i\Wel{}}}
\end{equation}

In Eqs.~\eqref{eq:coeff-1}--\eqref{eq:coeff-16} the terms $G_n$, $B_n$, $C_n$, $S_n$ and $Q_n$ are combinations of modified Bessel functions evaluated at $\kappa h$ and $\kappa$,
\begin{gather}
G_{n} = \frac{K_{n}(\kappa)}{K_{n}'(\kappa)}, \qquad B_{n} = \frac{I_{n}'(\kappa h)K_{n}(\kappa)-K_{n}'(\kappa h)I_{n}(\kappa)}{D_{n}}, \qquad C_{n} = \frac{I_{n}'(\kappa)K_{n}(\kappa h)-K_{n}'(\kappa)I_{n}(\kappa h)}{D_{n}},
\label{ap_eq:GBC_def}\\
S_{n} = \frac{1}{\kappa\,D_{n}}, \qquad Q_{n} = -\frac{1}{\kappa h\,D_{n}},
\label{ap_eq:SQ_def}
\end{gather}
with,
\begin{align}
D_{n} = I_{n}'(\kappa h)K_{n}'(\kappa)-K_{n}'(\kappa h)I_{n}'(\kappa).
\label{ap_eq:D_def}
\end{align}
Additionally, the coefficients $b_1,\dots,b_4$ read,
\begin{equation}
b_1= \left( \frac{n}{h^2}s_l \sqrt{\frac{\Wesl{}}{\Wel{}}} + 2\kappa + ns_l\sqrt{\frac{\Wesl{}}{\Wel{}}} \right) \qquad b_2= \left( ns_l\sqrt{\frac{\Wesl{}}{\Wel{}}} + \kappa \right) \left( \frac{n}{h^2}s_l \sqrt{\frac{\Wesl{}}{\Wel{}}} + \kappa \right)
\end{equation}
\begin{equation}
b_3= 2\left( \frac{n}{h^2}s_l \sqrt{\frac{\Wesl{}}{\Wel{}}} + \kappa \right) \qquad b_4= \left( \frac{n}{h^2}s_l \sqrt{\frac{\Wesl{}}{\Wel{}}} + \kappa \right)^2
\end{equation}

\section{Bounded evaluation of the Bessel-function combinations}
\label{app:bessel}
In this appendix, we provide the detailed mathematical developments for the evaluation of the inviscid dispersion relation of Eq.~\eqref{eq:dispersion} using (a) the exponentially scaled modified Bessel functions and (b) the uniform, large-order asymptotic expansions of Debye. Combining these two evaluation strategies with an appropriate switching criterion between the two methods prevents overflow during the numerical resolution of the dispersion relation while preserving good accuracy.

\subsection{Exponentially scaled evaluation route}
\label{app:scaled}
As explained in Sec.~\ref{sec:dispersion}, for $\chi = n\varphi(\kappa h/n)<\chi_c$, the modified Bessel functions are replaced by their exponentially scaled versions,
\begin{equation}
\widetilde I_{n}(\xi) = e^{-\xi}I_{n}(\xi), \qquad \widetilde K_{n}(\xi) = e^{+\xi}K_{n}(\xi), \qquad \widetilde I_{n}^{\,\prime}(\xi) \equiv e^{-\xi}I_{n}'(\xi), \qquad \widetilde K_{n}^{\,\prime}(\xi) \equiv e^{+\xi}K_{n}'(\xi).
\label{eq:scaled_def}
\end{equation}
Notice that $\widetilde I_{n}^{\,\prime}\neq\mathrm{d}\widetilde I_{n}/\mathrm{d}\xi$. The exponentially scaled Bessel functions can be directly computed using the Amos algorithm~\citep{Amos1986}. Writing each function in Eqs.~\eqref{eq:GBC_def}--\eqref{eq:SQ_def} in terms of Eq.~\eqref{eq:scaled_def} and canceling the corresponding exponential terms we obtain,
\begin{gather}
G_{n} = \frac{\widetilde K_{n}(\kappa)}{\widetilde K_{n}^{\,\prime}(\kappa)}, \qquad B_{n} = \frac{\mathcal E^{2}\,\widetilde I_{n}^{\,\prime}(\kappa h)\widetilde K_{n}(\kappa) - \widetilde K_{n}^{\,\prime}(\kappa h)\widetilde I_{n}(\kappa)} {\widetilde{\mathcal D}_{n}}, \qquad C_{n} = \frac{\widetilde I_{n}^{\,\prime}(\kappa)\widetilde K_{n}(\kappa h) - \mathcal E^{2}\,\widetilde K_{n}^{\,\prime}(\kappa)\widetilde I_{n}(\kappa h)} {\widetilde{\mathcal D}_{n}},
\label{eq:GBC_scaled}\\[1mm]
S_{n} = \frac{\mathcal E}{\kappa\,\widetilde{\mathcal D}_{n}}, \qquad Q_{n} = -\frac{\mathcal E}{\kappa h\,\widetilde{\mathcal D}_{n}},
\label{eq:SQ_scaled}
\end{gather}
with,
\begin{gather}
\widetilde{\mathcal D}_{n} = \mathcal E^{2}\,\widetilde I_{n}^{\,\prime}(\kappa h)\widetilde K_{n}^{\,\prime}(\kappa) - \widetilde K_{n}^{\,\prime}(\kappa h)\widetilde I_{n}^{\,\prime}(\kappa),
\label{eq:D_scaled}
\end{gather}
where the remaining exponential functions are grouped into the bounded term $\mathcal E=e^{-(\kappa-\kappa h)}=e^{-\kappa(1-h)}\in(0,1)$. This method alleviates the overflow problem for large arguments, \textit{i.e.} at high wavenumbers, $\kappa$. However, the exponentially scaled functions still overflow at high $\chi=n\varphi(\kappa h/n)$, which requires combining the present method with the asymptotic evaluation approach described in \ref{app:uniform}.

\subsection{Asymptotic-expansion evaluation route}
\label{app:uniform}
In this section, we describe the method used to evaluate the Bessel terms from Eqs.~\eqref{eq:GBC_def}--\eqref{eq:SQ_def} at $\chi>\chi_c$. Let $z=\xi/n$, $p=(1+z^{2})^{-1/2}$ and $\mathcal{J}(z)$ given by Eq.~\eqref{eq:eta}, the uniform large-order expansions of Debye~\citep{DLMF, Olver1974} for the modified Bessel functions and their derivatives read,
\begin{align}
I_{n}(nz) &\sim \frac{e^{+n\mathcal{J}}}{\sqrt{2\pi n}}\,\sqrt{p}\; \mathcal S_{I}(p,n), & I_{n}'(nz) &\sim \frac{e^{+n\mathcal{J}}}{\sqrt{2\pi n}}\,\frac{1}{z\sqrt{p}}\; \mathcal S_{I'}(p,n),
\label{eq:debye_I}\\
K_{n}(nz) &\sim \sqrt{\frac{\pi}{2n}}\,e^{-n\mathcal{J}}\,\sqrt{p}\; \mathcal S_{K}(p,n), & K_{n}'(nz) &\sim -\sqrt{\frac{\pi}{2n}}\,e^{-n\mathcal{J}}\,\frac{1}{z\sqrt{p}}\; \mathcal S_{K'}(p,n),
\label{eq:debye_K}
\end{align}
where $\mathcal{S}_I$, $\mathcal{S}_{I^\prime}$, $\mathcal{S}_K$ and $\mathcal{S}_{K^\prime}$ are the correction series, built from the Debye polynomials $U_{j}(p)$ and $V_{j}(p)$ \citep[\S10.41(ii)]{DLMF}
\begin{equation}\label{eq:series}
\mathcal S_{I} = \sum_{j=0}^{N_{D}}\frac{U_{j}(p)}{n^{j}}, \quad \mathcal S_{K} = \sum_{j=0}^{N_{D}}(-1)^{j}\frac{U_{j}(p)}{n^{j}}, \quad \mathcal S_{I'} = \sum_{j=0}^{N_{D}}\frac{V_{j}(p)}{n^{j}}, \quad \mathcal S_{K'} = \sum_{j=0}^{N_{D}}(-1)^{j}\frac{V_{j}(p)}{n^{j}},
\end{equation}
with $U_{0}=V_{0}=1$. Substituting Eqs.~\eqref{eq:debye_I}--\eqref{eq:debye_K} into Eqs.~\eqref{eq:GBC_def}--\eqref{eq:SQ_def}, each $I_n$ is again paired with a $K_n$ and the factors $e^{\pm n\mathcal{J}}$ cancel out to give,
\begin{gather}
G_{n} = -\,z_{b}p_{b}\,\frac{\mathcal S_{K,b}}{\mathcal S_{K',b}}, \qquad B_{n} = z_{b}p_{b}\, \frac{\mathcal S_{K',a}\mathcal S_{I,b} + E^{2}\,\mathcal S_{I',a}\mathcal S_{K,b}}{\mathcal D}, \qquad C_{n} = z_{a}p_{a}\, \frac{\mathcal S_{I',b}\mathcal S_{K,a} + E^{2}\,\mathcal S_{K',b}\mathcal S_{I,a}}{\mathcal D},
\label{eq:GBC_uniform}\\[1mm]
S_{n} = 2z_{a}\sqrt{p_{a}p_{b}}\;\frac{E}{\mathcal D}, \qquad Q_{n} = -2z_{b}\sqrt{p_{a}p_{b}}\;\frac{E}{\mathcal D},
\label{eq:SQ_uniform}
\end{gather}
with
\begin{equation}\label{eq:D_uniform}
\mathcal D = \mathcal S_{K',a}\mathcal S_{I',b} - E^{2}\,\mathcal S_{I',a}\mathcal S_{K',b}.
\end{equation}
In Eqs.~\eqref{eq:GBC_uniform}--\eqref{eq:D_uniform}, $z_{a}=\kappa h/n$, $z_{b}=\kappa/n$, $p_{a} = p(z_a)$, $p_{b} = p(z_b)$ and $\mathcal S_{I,a}$ is the correction series for $I_n$ evaluated at $p_a$. The only remaining exponential term is,
\begin{equation}
E = \exp\!\left\{-n\left[\mathcal{J}(z_{b})-\mathcal{J}(z_{a})\right]\right\},
\label{eq:E}
\end{equation}
which is bounded between 0 and 1.

The implementation of this evaluation method requires the correction series in Eq.~\eqref{eq:series} to be truncated at a certain $N_D$, which can be chosen so as to obtain a prescribed truncation error at the switching limit $\chi=\chi_c$. We have truncated the series at $N_{D}=3$, so that the first neglected term is $O(n^{-4})$. This truncation order gives a negligible numerical error at the switching boundary $\chi=\chi_c$.

\section*{CRediT authorship contribution statement}
\textbf{Marcos Gómez-Redondo:} Formal analysis, Investigation, Methodology, Software, Validation, Visualization, Writing -- original draft. \textbf{Daniel Martínez-Ruiz:} Conceptualization, Formal analysis, Methodology, Supervision, Writing -- review and editing. \textbf{Enrique Flores-Montoya:} Conceptualization, Methodology, Software, Supervision, Visualization, Writing -- review and editing.

\section*{Declaration of competing interest}
The authors declare that they have no known competing financial interests or personal relationships that could have appeared to influence the work reported in this paper.

\section*{Declaration of generative AI and AI-assisted technologies in the manuscript preparation process}
During the preparation of this work the authors used Claude (Anthropic) to assist the generation of the figures, to find typos, and to check the consistency of the equations and the implementation of the numerical method. After using this tool, the authors reviewed and edited the content as needed and take full responsibility for the content of the published article.

\section*{Acknowledgments}
M.G.R and E.F.M acknowledge ITP Aero and Agencia Estatal de Investigación MICIU/\allowbreak AEI/\allowbreak 10.13039/\allowbreak 501100011033 for the financial support under the RDI project SAFIRE (CPP2024-011547). DMR acknowledges the financial support of Agencia Estatal de Investigación MICIU/\allowbreak AEI/\allowbreak 10.13039/\allowbreak 501100011033 under project {PID2023-150646NB-I00}.

\bibliographystyle{elsarticle-num-names}
\bibliography{biblio}
\end{document}